\documentclass{iopjournal}
\usepackage{subcaption}
\usepackage[inkscapearea=page,inkscape=false]{svg}
\usepackage{tabularx}

\begin{document}

\articletype{Paper} %	 e.g. Paper, Letter, Topical Review...

\title{Nonlinear gyrokinetic prediction of core plasma profiles in the ASDEX-Upgrade tokamak using PORTALS-GX}

\author{X. Wang$^{1,*}$\orcid{0009-0008-4647-3221}, P. Rodriguez-Fernandez$^1$, N. Howard$^1$, B. Vanovac$^1$, R. Bielajew$^2$, P. Mantica$^3$, T. Happel$^4$, A. E. White$^1$, the ASDEX Upgrade Team$^5$, and the EUROfusion Tokamak Exploitation Team$^6$}

\affil{$^1$Plasma Science and Fusion Center, Massachusetts Institute of Technology, Cambridge, MA 02139, USA}

\affil{$^2$Rutherford Energy Ventures, Cambridge, MA 02139, USA}

\affil{$^3$Istituto per la Scienza e Tecnologia dei Plasmi, CNR, Milano, Italy}

\affil{$^4$Max-Planck-Institut für Plasmaphysik, Garching, Germany}

\affil{$^5$See T. Pütterich et al. 2026 (\url{https://doi.org/10.1088/1741-4326/ae61c8}) for the ASDEX Upgrade Team}

\affil{$^6$See N. Vianello et al. 2026 (\url{https://doi.org/10.1088/1741-4326/ae71ec}) for the EUROfusion Tokamak Exploitation Team}

\affil{$^*$Author to whom any correspondence should be addressed.}

\email{xxw@mit.edu}

% \keywords{sample term, sample term, sample term}

\begin{abstract}
Accurate prediction of fusion plasma density and temperature profiles is essential for assessing confinement and guiding the design of fusion devices. In this work, we introduce PORTALS-GX, a novel profile prediction framework that couples the Bayesian optimization capabilities of PORTALS \cite{rodriguez2024enhancing} with the pseudo-spectral, GPU-native, nonlinear flux-tube gyrokinetic code GX \cite{mandell2024gx}. To assess the physics fidelity of GX, we first conduct a detailed linear and nonlinear comparison against CGYRO for a realistic tokamak equilibrium --- an ASDEX-Upgrade (AUG) negative triangularity (NT) H-mode discharge \cite{vanovac2024pedestal}. Stand-alone simulations reveal that while GX accurately captures dominant ion-temperature gradient (ITG) turbulence, the simplified Dougherty collision operator tends to over-damp trapped-electron modes (TEM) and fails to capture micro-tearing modes (MTM). We then present the first application of GX to tokamak profile prediction, and the first experimental validation of GX for a tokamak, by using PORTALS-GX to predict the steady-state electron temperature, ion temperature, and electron density profiles of the AUG discharge. The predicted profiles show good agreement with both experimental measurements and previous PORTALS-CGYRO predictions across most of the radial locations to within 20\% fractional error, as transport in these regions is ITG-dominated. Deviations are primarily observed in the electron temperature profile which is more sensitive to TEM-driven transport, and is most significant in the deep core which is TEM-dominated and MHD-unstable. We conclude that PORTALS-GX is a reliable framework for predicting profiles in ITG-dominated regimes, enabling high physics fidelity, efficient computation, and flexible geometries for both tokamaks and stellarators. 
\end{abstract}

\section{Introduction}
\label{sec:Introduction}

The ability to model and predict the kinetic profiles of fusion plasmas is critical for development of magnetic confinement fusion towards breakeven and commercialization. This is because the fusion power attainable in a fusion device is intrinsically tied to the peak magnitude and shape of the temperature and density profiles. These are in turn determined by coupled interactions between macroscale MHD and neoclassical effects, and microscale turbulence dynamics, resulting in a nonlinear and multiscale problem. It is therefore common to employ empirical scaling relations like the IPB98(y,2) energy confinement time scaling for tokamaks \cite{iter1999chapter} or the ISS04 energy confinement time scaling for stellarators \cite{yamada2005characterization}, which interpolate from large datasets built from existing devices to approximate the transport losses. This is appropriate for initial scoping studies to explore large design spaces, but extrapolation to reactor design and performance optimization is less reliable. A physics-based framework is required for assessing mature designs to de-risk them and ensure performance targets are met.

A framework for profile prediction has multiple considerations to balance. A standard framework is comprised of an integrated transport solver that calculates the equilibrium kinetic profiles based on various sources and sinks, coupled with a model for neoclassical fluxes, and a model for turbulent fluxes. These three models are solved iteratively to converge to steady state kinetic profiles. For instance, the SPARC tokamak profiles \cite{rodriguez2020predictions, howard2021gyrokinetic} have been calculated with TRANSP \cite{pankin2025transp} as the equilibrium solver, NEO \cite{belli2008kinetic} as the neoclassical code, and TGLF \cite{staebler2007theory} or CGYRO \cite{candy2016high} as the turbulence code; the Infinity Two stellarator profiles \cite{guttenfelder2025predictions} were predicted with the T3D \cite{qian2022stellarator} transport solver, the neoclassical code SFINCS \cite{landreman2013comparison}, and the turbulence code GX \cite{mandell2024gx}. The gold standard for high-fidelity turbulence modeling is the nonlinear gyrokinetic model, which is incorporated by codes such as GX \cite{mandell2024gx}, CGYRO \cite{candy2016high}, and GENE \cite{jenko2000electron}. These codes solve the nonlinear delta-f gyrokinetic equation under the local flux-tube approximation, and are capable of modeling core fusion plasmas with high physics fidelity. By coupling multiple local gyrokinetic simulations at different radial locations to the transport solver, the effect of turbulence on the global profile can be included. However, nonlinear gyrokinetic codes are significantly more expensive to run than reduced models like the quasilinear gyrofluid code TGLF \cite{staebler2007theory}. Clever numerical schemes may be employed to reduce the number of nonlinear gyrokinetic simulations required to reach convergence --- a problem where machine learning and optimization techniques can be highly effective. Furthermore, certain turbulence codes like TGLF and CGYRO are optimized for axisymmetric geometries and cannot accommodate non-axisymmetric equilibria, whereas GENE and GX are candidates with more flexible geometry options for both tokamaks and stellarators.

In this work, we introduce the PORTALS-GX profile prediction framework, which attempts to simultaneously achieve high fidelity, high speed, and high plasma shaping flexibility. PORTALS \cite{rodriguez2024enhancing} uses Bayesian optimization to accelerate the iterative process of profile prediction. It uses the fluxes computed by a turbulence code to actively train a surrogate model and identify the next set of gradients to evaluate. Crucially, surrogate modeling in PORTALS is only used to improve the iterative process, while the fidelity of the turbulent flux computation is freely determined by the choice of the turbulence model coupled to this framework. This framework achieves converged profiles across multiple channels with as few as 10 to 20 iterations, which is one to two orders of magnitude faster than traditional approaches. PORTALS has previously been coupled to TGLF and CGYRO \cite{rodriguez2024enhancing}, and this work extends the coupling to GX. 

GX \cite{mandell2024gx} is chosen because like CGYRO, it is a nonlinear gyrokinetic code that gives high-fidelity, physics-based calculations of turbulent fluxes. In addition, GX natively targets graphic processors (GPUs), which are well-suited for the highly parallel 5D gyrokinetic problem. It also uses a pseudo-spectral representation for the entire phase-space, which efficiently computes the dominant terms in Fourier and velocity space with a minimal number of moments. These reasons make GX a promising candidate for fast, iterative turbulent flux calculations. Finally, GX also accepts both axisymmetric and non-axisymmetric equilibria, allowing it to handle both tokamak and stellarator geometries. This flexibility enables comparison between configurations and exploration of a wider design space under a single framework, further motivating the PORTALS-GX profile prediction framework.

In this paper, we first present a benchmark of GX against CGYRO for an experimental tokamak equilibrium --- a negative triangularity (NT) H-mode discharge from ASDEX-Upgrade (AUG) \cite{vanovac2024pedestal}. CGYRO was chosen as the target for benchmarking due to its history of rigorous benchmarking and validation \cite{candy2016high, merlo2016linear, howard2024simultaneous}, and the NT case was chosen as an example of a highly shaped tokamak plasma. While the GX code has been heavily used for simulations of stellarator plasmas \cite{guttenfelder2025predictions, landreman2025does}, literature on benchmarking and validation of the code against other gyrokinetic codes and against experiments is sparse. Mandell et al. \cite{mandell2024gx} remains the primary reference, covering the benchmarking of GX against GS2, CGYRO, and Stella in the tokamak Cyclone Base Case and the W7-X bean flux-tube. However, as the code was built with fusion reactor design as the primary goal, certain simplifications within the code should be cautiously examined. Particularly, the sole collision operator available in GX at the time of this work is the Dougherty model \cite{dougherty1964model}, which accounts only for like-species collisions, has no velocity dependence in the collision frequency, and does not differentiate the rate of pitch-angle scattering and slowing down. Furthermore, the implementation of Miller equilibrium in GX only extends to symmetric terms up to triangularity, and does not account for higher order symmetric terms like squareness, or any up-down asymmetry. In order to rigorously assess whether the simplifications in GX are appropriate and whether it is suitable for profile prediction in highly shaped tokamak plasmas and stellarators, we applied the code to a realistic tokamak plasma and included shaping terms up to triangularity, three gyrokinetic species (ions, electrons, and lumped impurities), finite beta, and finite collisionality. The linear and nonlinear results were compared to previous studies performed with CGYRO \cite{bielajew2025gyrokinetic} which uses a similar simulation set-up.  

The second major focus of this paper demonstrates the PORTALS-GX framework, with the first (to our knowledge) application of GX to predict tokamak plasma profiles and the first validation of GX against experimental profile measurements. The electron density, electron temperature and ion temperature profiles were self-consistently solved, accounting for neoclassical and turbulent transport, such that steady state flux matching were achieved simultaneously in the electron particle flux, electron heat flux, and ion heat flux channels. The resulting profiles were compared with profiles predicted by PORTALS-CGYRO, and with experimentally measured profiles.

% Input to the framework includes a magnetic equilibrium and results of TRANSP including auxiliary heating, ohmic heating, radiation losses, and particle sources, which are all assumed to be fixed quantities. The equilibrium electron density, electron temperature and ion temperature profiles will be varied. NEO and GX are used to calculate the neoclassical and turbulent fluxes respectively, and analytical expressions are used to calculate the exchange energy flux. PORTALS then checks for flux balance in three channels --- electron particle flux, electron heat flux, and ion heat flux --- and use the residual as optimization targets. It trains a surrogate model to inform the next set of profiles and gradients to evaluate in order to converge to flux-matched conditions across all three channels simultaneously. This enables us to predict the kinetic profiles given the engineering parameters as input, which we then compare with previous predictions by PORTALS-CGYRO, and with experimental profile measurements. 

The AUG NT plasma discharge used as the basis for this study is summarized in section \ref{sec:Experimental discharge and measurements}. The set-up for stand-alone linear and nonlinear gyrokinetic simulations performed with GX, as well as the PORTALS-GX profile prediction framework will be detailed in section \ref{sec:Gyrokinetic simulation and profile prediction set-up}. In section \ref{sec:Results and discussion}, the results of stand-alone linear and nonlinear comparison between GX and CGYRO for the AUG NT plasma are presented, followed by results of the predicted profiles from PORTALS-GX in comparison with PORTALS-CGYRO and experimental measurements. Finally, a summary and discussion of future work are included in section \ref{sec:Conclusion}.

\section{Experimental discharge and measurements}
\label{sec:Experimental discharge and measurements}

\begin{figure}[htbp]
\centering
    \includegraphics[width=0.8\textwidth]{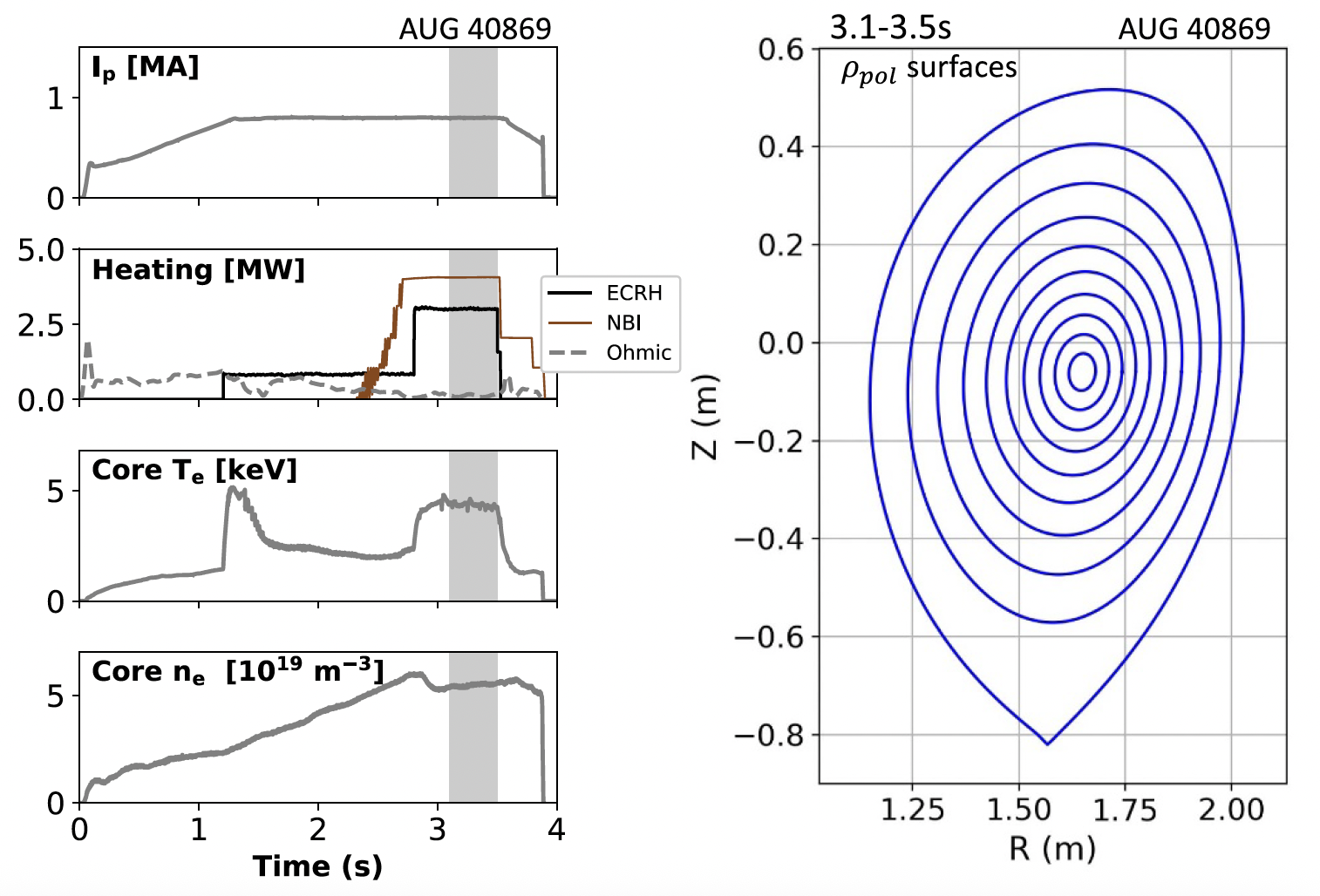}
\caption{Summary of the AUG discharge \#40869, with time traces of plasma current $I_p$, heating power (ECRH, NBI, and ohmic), core electron temperature $T_e$, and core electron density $n_e$ shown on the left, and contours of poloidal flux $\rho_{pol}$ from magnetic equilibrium reconstruction on the right. The gray shaded regions indicate the time window where steady state averages are taken. Reproduced from \cite{bielajew2025gyrokinetic}.}
\label{fig:AUG-40869}
\end{figure}

Discharge \#40869 from AUG, performed as part of the NT physics exploration efforts \cite{vanovac2024pedestal}, was chosen as the basis for this study due to the abundance of previous modeling and interpretive studies available for comparison, including profile predictions using PORTALS-CGYRO \cite{bielajew2025gyrokinetic} and ASTRA-TGLF \cite{aucone2024experiments}. The key engineering parameters are summarized in table \ref{tab:AUG-40869}, and time traces of selected parameters and the magnetic equilibrium of the discharge are shown in figure \ref{fig:AUG-40869}. The equilibrium reconstruction was obtained from the IDE framework \cite{fischer2016coupling}. The steady state time window is taken from 3.1 to 3.5 s. In particular, we noted that the plasma exhibits sawtooth instability in the core, and possesses an ELMy H-mode pedestal (characteristics of the NT ELM are distinct from positive triangularity H-mode plasmas, as detailed in \cite{vanovac2024pedestal}). Radial kinetic profile measurements were made with Thomson scattering \cite{kurzan2011edge} for $n_e$, Thomson scattering and electron cyclotron emission (ECE) \cite{rathgeber2013estimation} for $T_e$, and Charge Exchange Recombination Spectroscopy (CXRS) \cite{viezzer2012high, mcdermott2017extensions} for $T_i$. These diagnostics are integrated within the IDA framework \cite{fischer2010integrated}. 

\begin{table}[htbp]
\centering
    \begin{tabular}{c c c c c c c c c c}
    \hline
    $R_0$ & $a$ & $B_T$ & $I_p$ & $q_{95} $& $\delta_{av}$ & $\delta_u$ & $\delta_l$ & $P_{ECH}$ & $P_{NBI}$ \\
    1.65 m & 0.50 m & 2.5 T & 0.8 MA & 4.7 & -0.14 & -0.33 & 0.05 & 3.0 MW & 4.1 MW \\
    \hline
    \end{tabular}
\caption{Key engineering parameters of AUG discharge \#40869, with major radius $R_0$, minor radius $a$, magnetic field on axis $B_T$, plasma current $I_p$, safety factor at 95\% enclosed poloidal flux $q_{95}$, average triangularity at separatrix $\delta_{av}$, upper triangularity at separatrix $\delta_{u}$, lower triangularity at separatrix $\delta_{l}$, electron cyclotron heating power $P_{ECH}$, and neutral beam injection power $P_{NBI}$.}
\label{tab:AUG-40869}
\end{table}

\section{Gyrokinetic simulation and profile prediction set-up}
\label{sec:Gyrokinetic simulation and profile prediction set-up}

We start with the flux-matched profiles predicted by PORTALS-CGYRO, as well as magnetic equilibrium reconstruction of the discharge as the inputs to GX. Settings for stand-alone linear and nonlinear gyrokinetic simulations previously performed \cite{bielajew2025gyrokinetic} with CGYRO were used to match the set-up on GX as closely as possible for a benchmarking comparison. This allows us to compare how the two codes calculate turbulence instability and transport based on the same set of profiles and equilibrium. However, there are specific differences between the two codes, as detailed below, that could not be matched. Therefore, the comparison between these two codes made here should not be interpreted as an strict verification exercise \cite{terry2008validation} in which all settings are identical, but rather a qualitative test for the utility of GX as a model for realistic tokamak scenario when employing its highest fidelity settings. 

% \begin{figure}
% \centering
%     \includegraphics[width=0.8\textwidth]{figures/workflow.png}
% \caption{Workflow of this study, which includes a comparison between linear and nonlinear results of CGYRO and GX for the same profile, and between PORTALS-CGYRO predictions, PORTALS-GX predictions, and experimental profiles for the same flux-matched conditions. Items in red were performed in this study, and items in gray were performed in previous studies \cite{bielajew2025gyrokinetic, vanovac2024pedestal}.}
% \label{fig:workflow}
% \end{figure}

\subsection{Gyrokinetic simulation set-up}
\label{sec:Gyrokinetic simulation set-up}

Five radial locations were evaluated for both codes, at $r/a=$ [0.35, 0.55, 0.75, 0.83, 0.90] (the radial coordinate is defined as $r/a=\frac{R_{max} - R_{min}}{R_{max, LCFS} - R_{min, LCFS}}$). Three gyrokinetic species were included, namely the electrons, deuterium ions, and lumped impurities with an estimated charge of $Z=5.67$ which is consistent with measured impurity concentrations. Finite beta effects including both $A_\parallel$ and $B_\parallel$ fluctuations were included in GX, but the choice was made to evolve only $A_\parallel$ in CGYRO in the previous study \cite{bielajew2025gyrokinetic}. Finite collisionality effects were also included in both codes. Table \ref{tab:resolutions} details the box size and grid resolutions used in the linear and nonlinear simulations for both GX and CGYRO, which were matched as closely as possible and chosen via resolution scans to ensure that the observed modes were correctly resolved. 

The set-up of the two codes differ primarily in terms of velocity-space representation, shaping moments, and collision operator. CGYRO uses the energy $\epsilon$ and pitch angle $\xi$ coordinates to decompose the velocity-space, and discretizes them using Laguerre and Legendre polynomials. GX instead uses magnetic moment $\mu B$ and parallel velocity $v_\parallel$ representation, and Laguerre-Hermite spectral decomposition. The magnetic equilibrium in CGYRO was described with Miller extended harmonics (MXH) \cite{arbon2021rapidly}, which included elongation, five up-down symmetric terms, five up-down asymmetric terms, and their respective shear terms. On the other hand, GX uses the preceding Miller parameters \cite{miller1998noncircular}, which includes elongation, triangularity, and their respective shear terms, but neglects higher order symmetric terms and any asymmetric terms. Squareness, the dominant symmetric term neglected, amounts to $0.00032 < |\zeta| < 0.026$ within the simulation domain, and tilt, the dominant asymmetric term neglected, has values within $0.11 < |c_0| < 0.17$. The effect of neglecting these shaping terms will not be the focus of this work. For collision operators, the only option in GX is the Dougherty model, which is fully diagonal and neglects unlike-species collisions, assumes a constant collision frequency for each species independent of velocity, and does not separate pitch angle scattering and slowing down. It is, however, very sparse in the Laguerre-Hermite velocity-space representation and is hence computationally inexpensive. In contrast, the CGYRO simulations used the Sugama model \cite{sugama2009linearized} (not available in GX), which is a multi-species operator that correctly accounts for both like-species and unlike-species collisions, accurately reflects the $\nu \propto 1/v^3$ dependence of the collision frequency on velocity, and separately evolves the pitch angle scattering and slowing down dynamics. 

\begin{table}[htbp]
    \centering
    
    \begin{subtable}[t]{0.45\textwidth} % table (00)
        \centering
        \caption{Linear GX}
        \begin{tabular}{|c|c|c|c|c|c|}
            \hline
            $r/a$                               & 0.35 & 0.55 & 0.75 & 0.83 & 0.90 \\ \hline
            $L_x$                               & \multicolumn{5}{|c|}{$\sim 126 \rho_s$} \\ \hline
            $L_y$                               & \multicolumn{5}{|c|}{$126 \rho_s$} \\ \hline
            $\min(k_y\rho_s)$                   & \multicolumn{5}{|c|}{0.05} \\ \hline
            $\max(k_y\rho_s)$                   & \multicolumn{5}{|c|}{2.40} \\ \hline
            $N_{k_x}$                           & \multicolumn{5}{|c|}{24} \\ \hline
            $N_{k_y}$                           & \multicolumn{5}{|c|}{48} \\ \hline
            $N_\theta$                          & \multicolumn{5}{|c|}{96} \\ \hline
            $N_{\mu B}$                         & \multicolumn{5}{|c|}{16} \\ \hline
            $N_{v_\parallel}$                   & \multicolumn{5}{|c|}{48} \\ \hline
        \end{tabular}
    \end{subtable}
    \hfill
    \begin{subtable}[t]{0.45\textwidth} % table (01)
        \centering
        \caption{Linear CGYRO}
        \begin{tabular}{|c|c|c|c|c|c|}
            \hline
            $r/a$                               & 0.35 & 0.55 & 0.75 & 0.83 & 0.90 \\ \hline
            $L_x$                               & \multicolumn{5}{|c|}{$\sim 107 \rho_s$} \\ \hline
            $L_y$                               & \multicolumn{5}{|c|}{$107 \rho_s$} \\ \hline
            $\min(k_y\rho_s)$                   & \multicolumn{5}{|c|}{0.10} \\ \hline
            $\max(k_y\rho_s)$                   & \multicolumn{5}{|c|}{2.40} \\ \hline
            $N_{k_x}$                           & \multicolumn{5}{|c|}{24} \\ \hline
            $N_{k_y}$                           & \multicolumn{5}{|c|}{40} \\ \hline
            $N_\theta$                          & \multicolumn{5}{|c|}{24} \\ \hline
            $N_{\epsilon}$                      & \multicolumn{5}{|c|}{8} \\ \hline
            $N_{\xi}$                           & \multicolumn{5}{|c|}{24} \\ \hline
        \end{tabular}
    \end{subtable}

    \vskip\baselineskip

    \begin{subtable}[t]{0.45\textwidth} % table (10)
        \centering
        \caption{Nonlinear GX}
        \begin{tabular}{|c|c|c|c|c|c|}
            \hline
            $r/a$                               & 0.35 & 0.55 & 0.75 & 0.83 & 0.90 \\ \hline
            $L_x$                               & \multicolumn{2}{|c|}{$\sim 88 \rho_s$} & \multicolumn{3}{|c|}{$\sim 119 \rho_s$} \\ \hline
            $L_y$                               & \multicolumn{2}{|c|}{$88 \rho_s$} & \multicolumn{3}{|c|}{$119 \rho_s$} \\ \hline
            $\min(k_y\rho_s)$                   & \multicolumn{2}{|c|}{0.07} & \multicolumn{3}{|c|}{0.05} \\ \hline
            $\max(k_y\rho_s)$                   & \multicolumn{2}{|c|}{2.21} & \multicolumn{3}{|c|}{1.11} \\ \hline
            $N_{k_x}$                           & \multicolumn{5}{|c|}{255} \\ \hline
            $N_{k_y}$                           & \multicolumn{2}{|c|}{32} & \multicolumn{3}{|c|}{22} \\ \hline
            $N_\theta$                          & \multicolumn{5}{|c|}{24} \\ \hline
            $N_{\mu B}$                         & \multicolumn{5}{|c|}{4} \\ \hline
            $N_{v_\parallel}$                   & \multicolumn{5}{|c|}{8} \\ \hline
        \end{tabular}
    \end{subtable}
    \hfill
    \begin{subtable}[t]{0.45\textwidth} % table (11)
        \centering
        \caption{Nonlinear CGYRO}
        \begin{tabular}{|c|c|c|c|c|c|}
            \hline
            $r/a$                               & 0.35 & 0.55 & 0.75 & 0.83 & 0.90 \\ \hline
            $L_x$                               & \multicolumn{2}{|c|}{$\sim 89 \rho_s$} & \multicolumn{3}{|c|}{$\sim 120 \rho_s$} \\ \hline
            $L_y$                               & \multicolumn{2}{|c|}{$89 \rho_s$} & \multicolumn{3}{|c|}{$120 \rho_s$} \\ \hline
            $\min(k_y\rho_s)$                   & \multicolumn{2}{|c|}{0.07} & \multicolumn{3}{|c|}{0.05} \\ \hline
            $\max(k_y\rho_s)$                   & \multicolumn{2}{|c|}{2.53} & \multicolumn{3}{|c|}{1.25} \\ \hline
            $N_{k_x}$                           & \multicolumn{5}{|c|}{512} \\ \hline
            $N_{k_y}$                           & \multicolumn{2}{|c|}{36} & \multicolumn{3}{|c|}{24} \\ \hline
            $N_\theta$                          & \multicolumn{5}{|c|}{24} \\ \hline
            $N_{\epsilon}$                         & \multicolumn{5}{|c|}{8} \\ \hline
            $N_{\xi}$                   & \multicolumn{5}{|c|}{24} \\ \hline
        \end{tabular}
    \end{subtable}

\caption{Radial box size $L_x$, binormal box size $L_y$, minimum and maximum binormal mode number $k_y \rho_s$ and number of grid points in the three spatial and two velocity coordinates used for the linear and nonlinear simulations in GX and CGYRO.}
\label{tab:resolutions}
\end{table}

\subsection{Profile prediction set-up}
\label{sec:Profile prediction set-up}

Following the stand-alone comparison, the same nonlinear GX set-up was integrated into the PORTALS profile prediction framework. The goal of the PORTALS framework is to predict the electron temperature, ion temperature, and electron density profiles simultaneously, given fixed heating sources, particle sources, and magnetic equilibrium. was used to determine the target electron and ion heat fluxes from power balance, accounting for ECH, NBI, ohmic heating, radiation, and electron–ion energy exchange, and the target particle flux from particle balance, accounting for NBI fueling, gas fueling, and recycling. The framework can include any gyrokinetic code, and we specify the framework as PORTALS-GX or PORTALS-CGYRO when the respective code is incorporated. 

The gradients of the profiles predicted by PORTALS-CGYRO were used as the initial guess for this PORTALS-GX prediction. For each iteration, at each of the aforementioned radial locations, NEO \cite{belli2008kinetic} was used to calculate the neoclassical transport fluxes and GX was used to calculate the turbulent transport fluxes. Radiative heat flux and collisional exchange heat flux were calculated with analytical expressions, and alpha heat flux was neglected as it is insignificant in this D-D plasma. PORTALS then compares the target electron heat flux, ion heat flux, and electron particle flux with the transport fluxes for flux-matching, and uses Bayesian optimization to evaluate the next set of gradients to iterate. When the transport fluxes are sufficiently close to the target fluxes at each location and across all channels, the flux-matched gradients $a/L_{T_e}$, $a/L_{T_i}$, and $a/L_{n_e}$ are obtained. 

Linear interpolation is used to join the gradients computed at these discrete radial locations. Assumptions must be made about the core and edge boundary conditions. The gradients at $r/a = 0$ is set to 0 and linearly interpolated to the nearest simulation location, and experimentally measured profiles are used at $r/a > 0.90$. The gradients can then be integrated to obtain the predictions of the core profiles. This set of predicted profiles can then be compared to the initial PORTALS-CGYRO predicted profiles and the experimentally measured profiles to evaluate the efficacy of the PORTALS-GX framework.

% \begin{figure}
% \centering
%     \includegraphics[width=0.8\textwidth]{figures/PORTALS-GX_framework.png}
% \caption{Summary of the PORTALS-GX framework. Experimental input such as heating and radiative power profiles are analyzed with interpretive TRANSP to produce the initial kinetic profiles, and alongside the magnetic equilibrium, form the static global equilibrium for profile prediction iterations. Each iteration begins with discretizing the global equilibrium into several radially local flux-tube inputs for GX to compute the local turbulent fluxes. These are fed into PORTALS, which separately calls NEO to compute the local neoclassical fluxes. PORTALS take these local fluxes to evaluate local power balance, and suggests the next set of gradients that minimizes the difference between transport and target fluxes. Iterations are repeated until steady state flux matching is achieve across all three channels, resulting in flux-matched gradients and profiles.}
% \label{fig:PORTALS-GX_framework}
% \end{figure}

\section{Results and discussion}
\label{sec:Results and discussion}

The results of the stand-alone linear and nonlinear comparison between GX and CGYRO for the AUG NT plasma are presented, followed by results of the predicted profiles from PORTALS-GX in comparison with PORTALS-CGYRO and experimental measurements.

\subsection{Linear gyrokinetic simulations}
\label{sec:Linear gyrokinetic simulations}

\begin{figure}[htbp]
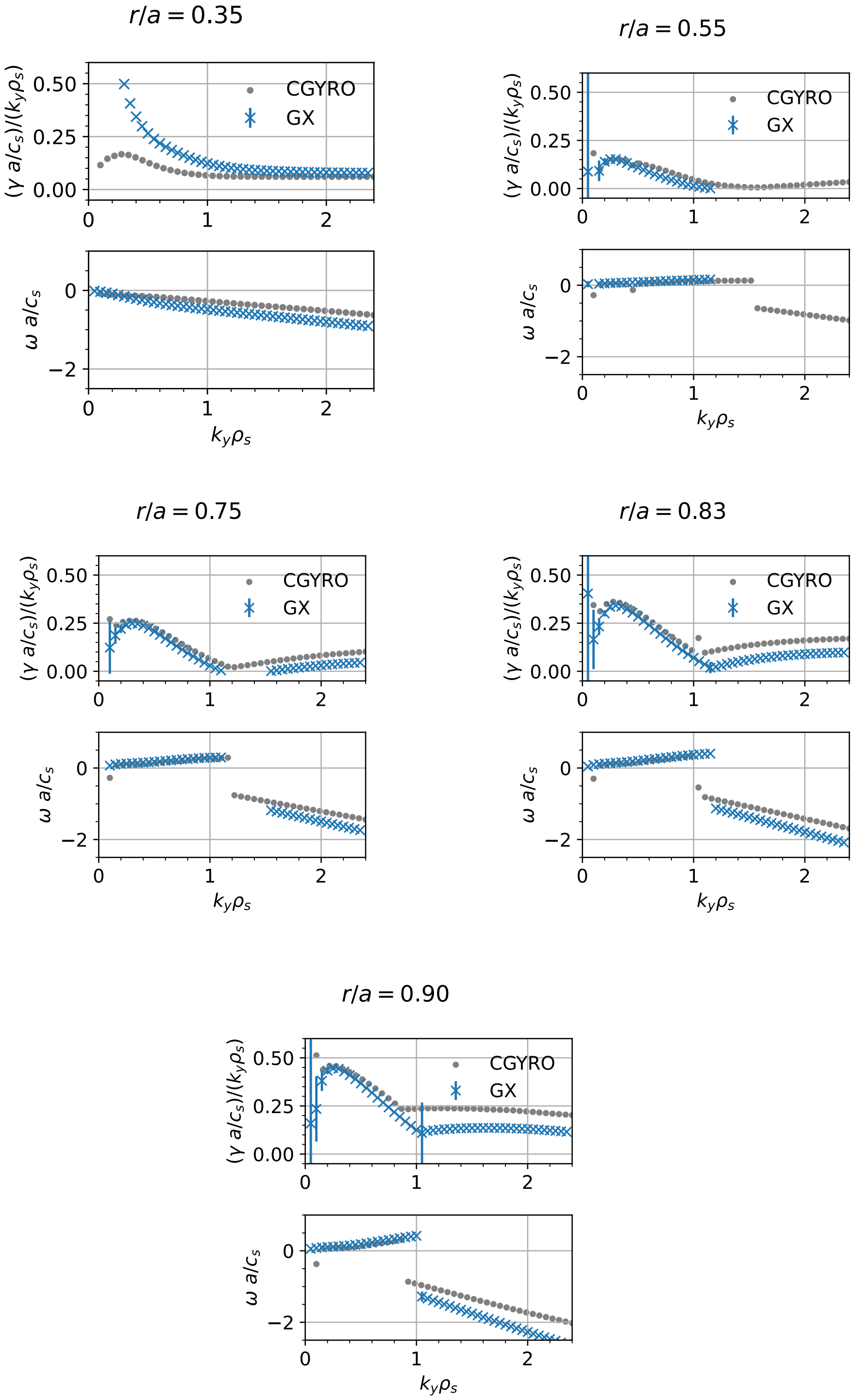

    \centering
    
    \hfil
    \begin{subfigure}[b]{0.35\textwidth}
        \centering
        \includesvg[width=\textwidth]{figures/aug_nt_iter_0_linear_spectrum_0.35.svg}
        \label{fig:aug_nt_iter_0_linear_spectrum_0.35}
    \end{subfigure}
    \hspace{1cm}
    \begin{subfigure}[b]{0.35\textwidth}
        \centering
        \includesvg[width=\textwidth]{figures/aug_nt_iter_0_linear_spectrum_0.55.svg}
        \label{fig:aug_nt_iter_0_linear_spectrum_0.55}
    \end{subfigure}
    \hfil

    \hfil
    \begin{subfigure}[b]{0.35\textwidth}
        \centering
        \includesvg[width=\textwidth]{figures/aug_nt_iter_0_linear_spectrum_0.75.svg}
        \label{fig:aug_nt_iter_0_linear_spectrum_0.75}
    \end{subfigure}
    \hspace{1cm}
    \begin{subfigure}[b]{0.35\textwidth}
        \centering
        \includesvg[width=\textwidth]{figures/aug_nt_iter_0_linear_spectrum_0.83.svg}
        \label{fig:aug_nt_iter_0_linear_spectrum_0.83}
    \end{subfigure}
    \hfil
    
    \begin{subfigure}[b]{0.35\textwidth}
        \centering
        \includesvg[width=\textwidth]{figures/aug_nt_iter_0_linear_spectrum_0.90.svg}
        \label{fig:aug_nt_iter_0_linear_spectrum_0.90}
    \end{subfigure}
    
    \caption{Linear growth rate (top row) and real frequency (bottom row) computed by CGYRO in grey dots and GX in blue crosses. From left to right, the radial locations $r/a = $ [0.35, 0.55, 0.75, 0.83, 0.90] were evaluated. Ion-scale turbulence spectra within $0 < k_y \rho_s < 2.4$ are shown, where the binormal wavenumber $k_y$ is normalized by the ion sound gyroradius $\rho_s$. The normalized growth rate $\gamma a / c_s$, where $a$ is the minor radius and $c_s$ is the sound speed, is further divided by $k_y \rho_s$ as a proxy for heat diffusivity in order to identify the dominant mode \cite{creely2019criteria}. The real frequency $\omega$ is likewise normalized by $a / c_s$, with positive frequency indicating ion diamagnetic drift direction and negative frequency corresponding to electron diamagnetic drift direction.}
    \label{fig:linear_growthrate_spectrum}
\end{figure}

The linear growth rate spectrum and real frequency of the ion-scale modes at the five chosen radial locations are presented in figure \ref{fig:linear_growthrate_spectrum}. The same magnetic equilibrium and profiles obtained from the PORTALS-CGYRO prediction were used for both GX and CGYRO gyrokinetic simulations, with minor differences in box size and resolution, and major differences in collision operator and geometry parametrization as discussed in section \ref{sec:Gyrokinetic simulation set-up}. Since the simulation set-up for the two codes are not identical in the benchmark, this is not a strict verification. Instead, this comparison aims to assess the fidelity of GX at its maximum capability in computing ion-scale turbulence stability, with the more extensively validated CGYRO results serving as the baseline. A summary of the instabilities identified is provided in table \ref{tab:linear_modes}. 

\begin{table}[htbp]
\centering
\small
\begin{tabular}{| c | l | l |}
\hline
$r/a$ & GX & CGYRO \\
\hline
0.35 & Sub-dominant ITG at $k_y \rho_s < 0.2$ & TEM at all $k_y \rho_s$ \\
     & Dominant TEM at $k_y \rho_s > 0.2$ & \\
     & Internal kink-ballooning mode at $k_y \rho_s \rightarrow 0$ & \\
\hline
0.55 & Dominant ITG at $k_y \rho_s < 1.2$ & Dominant ITG at $k_y \rho_s < 1.5$ \\
     &  & Sub-dominant TEM at $k_y \rho_s > 1.5$ \\
     & & Sub-dominant MTM at $k_y \rho_s = 0.1$ \\
\hline
0.75 & Dominant ITG at $k_y \rho_s < 1.2$ & Dominant ITG at $k_y \rho_s < 1.2$ \\
     & Sub-dominant TEM at $k_y \rho_s > 1.5$ & Sub-dominant TEM at $k_y \rho_s > 1.2$ \\
     & & Sub-dominant MTM at $k_y \rho_s = 0.1$ \\
\hline
0.83 & Dominant ITG at $k_y \rho_s < 1.2$ & Dominant ITG at $k_y \rho_s < 1.0$ \\
     & Sub-dominant TEM at $k_y \rho_s > 1.2$ & Sub-dominant TEM at $k_y \rho_s > 1.0$ \\
     & & Sub-dominant MTM at $k_y \rho_s = 0.1$ \\
\hline
0.90 & Dominant ITG at $k_y \rho_s < 1.0$ & Dominant ITG at $k_y \rho_s < 0.9$ \\
     & Sub-dominant TEM at $k_y \rho_s > 1.0$ & Sub-dominant TEM at $k_y \rho_s > 0.9$ \\
     & & Sub-dominant MTM at $k_y \rho_s = 0.1$ \\
\hline
\end{tabular}
\caption{Summary of all dominant and sub-dominant modes identified in linear GX and CGYRO simulations at the chosen radial locations.}
\label{tab:linear_modes}
\end{table}

\subsubsection{Ion-temperature gradient (ITG)}
\label{sec:Ion-temperature gradient (ITG)}

At the locations $0.55<r/a<0.90$, excellent agreement between the growth rates and real frequencies were observed for $k_y \rho_s < 1$. These modes propagate in the ion diamagnetic drift direction, and can be identified as ion temperature gradient (ITG) instabilities. This indicates that the simplified collision and geometry models used in GX is adequate in capturing the linear dynamics of ITG turbulence. The ITG modes are the dominant instabilities in these locations, which is consistent with the widely held expectation that core transport should be dominated by ITG turbulence for both modern tokamak experiments \cite{dimits2000comparisons, horton1999drift} and future reactors like ITER \cite{doyle2007chapter}. This substantiates GX as a useful tool to study transport in ITG-dominated regimes.

\subsubsection{Trapped-electron mode (TEM)}
\label{sec:Trapped-electron mode (TEM)}

For the same locations, a transition from ion- to electron-drift direction is observed for higher wavenumbers of $1.0 < k_y \rho_s < 2.4$, which indicates a transition from ITG to trapped electron mode (TEM) turbulence. This transition to TEM-dominant regime at high $k_y \rho_s$ is characteristic of AUG plasmas with high $T_e/T_i$ ratio, which is approximately 3 for this discharge. Although the transition is observed for both codes, GX consistently underestimate the growth rate and overestimate the real frequency of TEM instabilities, and even predicted that certain modes near the transition wavenumbers with very low growth rates are completely stabilized. The underestimation of TEM is especially apparent at outer radii. This over-damping of TEM instabilities strongly suggests that the simple Dougherty collision operator is insufficient in describing TEM dynamics. Due to the assumption that collision frequency is independent of velocity rather than the correct $\nu \sim 1/v^3$ dependence, collision frequency for trapped electrons at the high-velocity tail of the distribution function could be overestimated, which results in an artificially increased de-trapping rate. As these high-velocity trapped electrons are the main driver of TEM, the increased de-trapping damps the TEM growth rate. This effect is more significant at larger radii, and could be due to either increased collisionality at the edge, or increased penetration of up-down asymmetric and higher order shaping such as tilt and squareness at the edge which has been neglected. Even with these considerations, TEM is thought to be subdominant in most standard tokamaks and could even be eliminated in optimized stellarators \cite{guttenfelder2025predictions, xanthopoulos2007gyrokinetic}. However, it is not uncommon for TEM to dominate over ITG in core transport, particularly in regimes of high density gradient, dominant electron heating, and low collisionality \cite{ryter2003electron, ida2021characteristics}. 

\subsubsection{Micro-tearing mode (MTM)}
\label{sec:Micro-tearing mode (MTM)}

For this NT H-mode plasma, it was reported \cite{bielajew2025gyrokinetic} that micro-tearing modes (MTM) are observed at $k_y \rho_s = 0.1$ at these locations, indicated by the appearance of an electron-directed mode at this wavenumber computed by CGYRO across $r/a = $ 0.55 to 0.90. This is however not observed in GX. The over-damping and/or stabilization of MTM in GX can similarly be attributed to the limitation of the Dougherty collision operator. The lack of $\nu \sim 1/v^3$ dependence, combined with the lack of $e-i$ collisions, results in missing parallel resistivity. Hence, GX cannot properly model the tearing of magnetic field lines, and significantly under-predicts the growth rate of MTM or even fails to destabilize the mode. While the physics fidelity is compromised, the impact on transport and performance is device-specific. Being electromagnetic and collisional in nature, MTM is more relevant in high-$\beta$ devices such spherical tokamaks, and could even dominate core transport in high density discharges \cite{guttenfelder2019initial}. It can also be excited in pedestal regions of high density plasmas \cite{mcclenaghan2023transition}. However, MTM play a less crucial role in most low-$\beta$ and high field devices, and in the core region of most standard tokamaks.

\subsubsection{MHD mode}
\label{sec:MHD mode}

\begin{figure}[htbp]
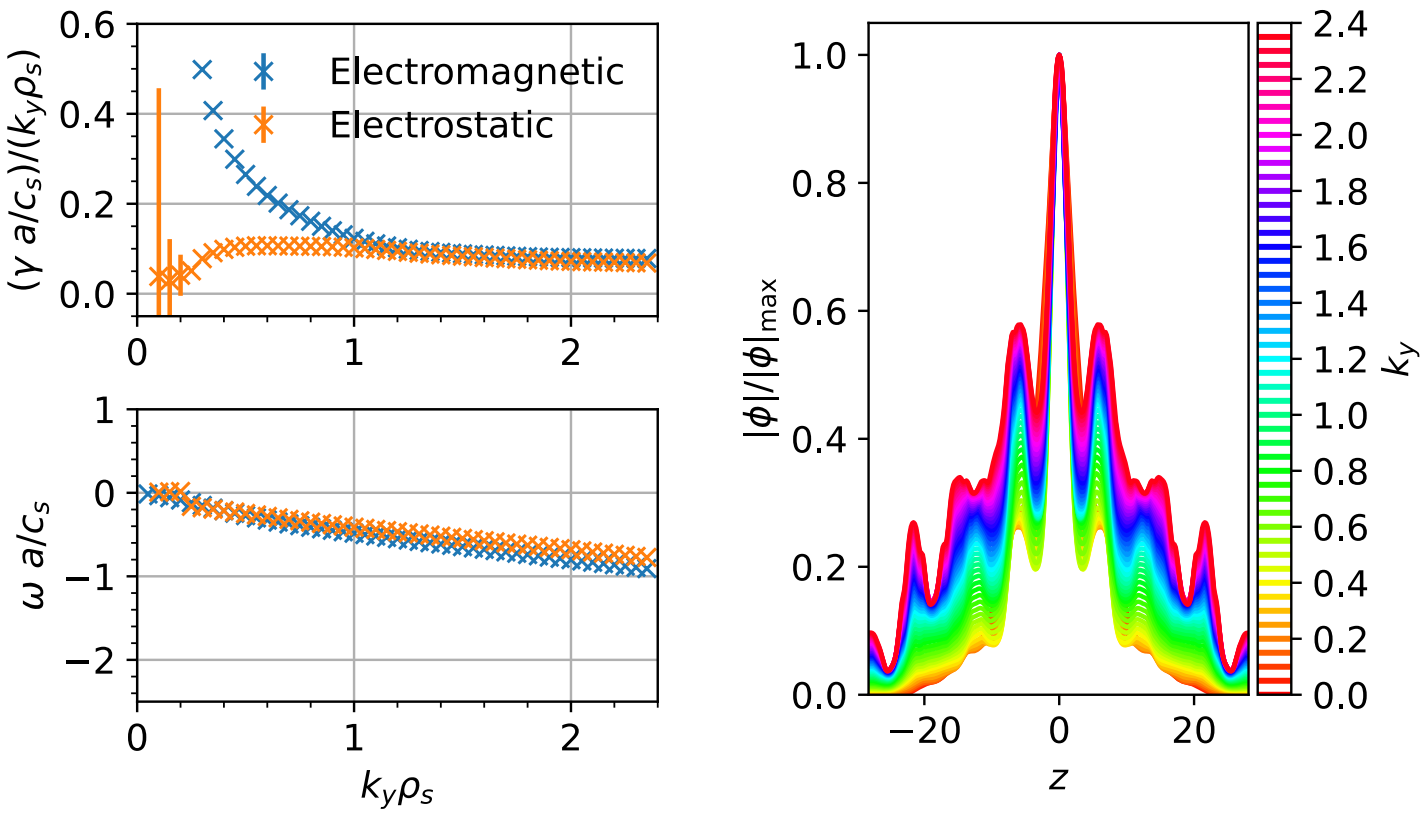

    \centering
    
    \begin{subfigure}[b]{0.3\textwidth}
        \centering
        \includesvg[width=\textwidth]{figures/aug_nt_iter_0_linear_spectrum_0.35_esem.svg}
        \label{fig:aug_nt_iter_0_linear_spectrum_0.35_esem}
    \end{subfigure}
    % \hfill % Adds horizontal space between the two figures in the row
    \begin{subfigure}[b]{0.325\textwidth}
        \centering
        \includesvg[width=\textwidth]{figures/aug_nt_iter_0_linear_spectrum_0.35_phiz.svg}
        \label{fig:aug_nt_iter_0_linear_spectrum_0.35_phiz}
    \end{subfigure}
    
    \caption{Left: the normalized growth rates and real frequencies of the linear modes at $r/a=0.35$, with blue crosses denoting the electromagnetic simulation results and orange crosses denoting the electrostatic simulations with the $\beta$ and $\beta'$ parameters set close to 0. Right: the fluctuation amplitude of the electrostatic potential normalized to the maximum value, $|\phi|/|\phi|_{max}$, as a function along the field line, $z$, with colors representing different values of $k_y$.}
    \label{fig:linear_analysis_0.35}
\end{figure}

At $r/a=0.35$, CGYRO simulations showed that TEM is dominant across the entire spectrum of $0 < k_y \rho_s < 2.4$, which aligns with the large $T_e/T_i$ ratio at this location due to ECRH deposition in the vicinity, as well as the low collisionality \cite{vanovac2024pedestal}. The result from GX is substantially different, showing electron-directed modes across most of the spectrum but at higher frequencies and higher growth rates that CGYRO simulations. The growth rates diverge to unphysical values as $k_y \rho_s$ approaches 0. To deduce the nature of the instabilities identified by GX at this location, the sensitivity of the modes to electromagnetic terms, as well as the structure of the modes in ballooning space were investigated, and the results are shown in figure \ref{fig:linear_analysis_0.35}. The electromagnetic terms are controlled by the $\beta$ and $\beta'$ parameters, which are 0.010 and 0.052 respectively at this location. By setting these values close to 0 (but not exactly 0 for numerical stability), the electromagnetic and electrostatic limits of the GX simulations can be compared. 

In the electrostatic limit, the diverging growth rates at low $k_y$ are suppressed, which now resembles the CGYRO results at the same location much more closely, albeit with ITG-dominated modes at small values of $k_y$ which is consistent with the overdamping of TEM at other locations. The fluctuation amplitude of the electrostatic potential $|\phi|$ along the field line shows a symmetric structure about the outboard midplane. It can be surmised that an electromagnetic instability with even parity and diverging growth rates at low $k_y$ coexists with the ITG and TEM, and is found only at $r/a=0.35$. Kinetic Ballooning Modes (KBM) are typically responsible for low-$k_y$ electromagnetic turbulence in core plasmas, but they are ruled out in this case since they do not continue to increase as $k_y \rho_s \rightarrow 0$ but usually peak at $k_y \rho_s \approx 0.1$ to 0.3. We also noted that the experimentally reconstructed magnetic equilibrium has safety factor $q=1.0$ and global shear $\hat{s}=0.3$ at this radial location. Furthermore, sawtooth instabilities were also observed in the plasma core from the experiment. 

These evidences point to the existence of an MHD instability --- specifically, an internal kink-ballooning mode. The electromagnetic nature of the instability is consistent with ideal MHD modes which involves $A_\parallel$ and/or $B_\parallel$ fluctuations. The diverging growth rate can be explained as all stabilization effects of MHD instabilities including magnetic tension, profile shear, and FLR effects vanish at low $k_y$ in the gyrokinetic picture, allowing macroscopic fluid modes to grow without damping. Ideal MHD modes should have zero frequency, but can be shifted by diamagnetic effects from TEM to take on electron diagmagnetic drift frequencies. The values of $q$ and $\hat{s}$ are also consistent with typical regimes for an $m=1, n=1$ internal kink mode. However, kink modes tend to be flat and extended along field lines, rather than the localized ballooning structure that was observed, which strongly suggests a mixed mode with coupled current and pressure gradient drives. 

The reason that this MHD instability was detected in GX but not CGYRO was likely because electromagnetic simulations in GX always evolve all components of the field, including $\phi$, $A_\parallel$, and $B_\parallel$, while the CGYRO simulation was set up to evolve only $\phi$ and $A_\parallel$. By neglecting $B_\parallel$ contributions, CGYRO could have artificially raised the MHD stability limit, whereas GX was better able to capture the experimentally observed MHD instability. This hypothesis could be better examined with a stricter comparison between CGYRO and GX in the electrostatic and fully electromagnetic limits, but is outside of the scope of this paper and left as future work. It is important to note that while GX has captured the qualitative behavior of the MHD mode, it is not expected to give quantitatively correct calculations since the local flux-tube and delta-f assumptions break down as fluctuations approach the size of the system and amplitudes become comparable to equilibrium quantities. This would also be true for CGYRO if the MHD mode were to be destabilized in the calculations. As a side note, while these delta-f flux-tube gyrokinetic codes would fail to correctly capture MHD instabilities, a full-f global gyrokinetic code relaxes the local assumptions and is capable of capturing the interplay between MHD and turbulence modes, as demonstrated in \cite{brioschi2026impact} using the global GENE code.

\subsection{Nonlinear gyrokinetic simulations}
\label{sec:Nonlinear gyrokinetic simulations}

Obtaining the correct transport fluxes requires correct calculations of the linear stability and dominant modes, as well as correct calculations of nonlinear saturation, which is dominated by interaction with zonal flows for ion-scale turbulence like ITG and TEM. Hence, to check that GX accurately captures the nonlinear ion-scale turbulent dynamics, we perform nonlinear simulations with GX using settings that closely match CGYRO simulations, with matched radial locations, magnetic equilibrium, and kinetic gradients, but with the same caveats as mentioned in section \ref{sec:Linear gyrokinetic simulations}. 

\begin{figure}
\centering
    \includesvg[width=1.0\textwidth]{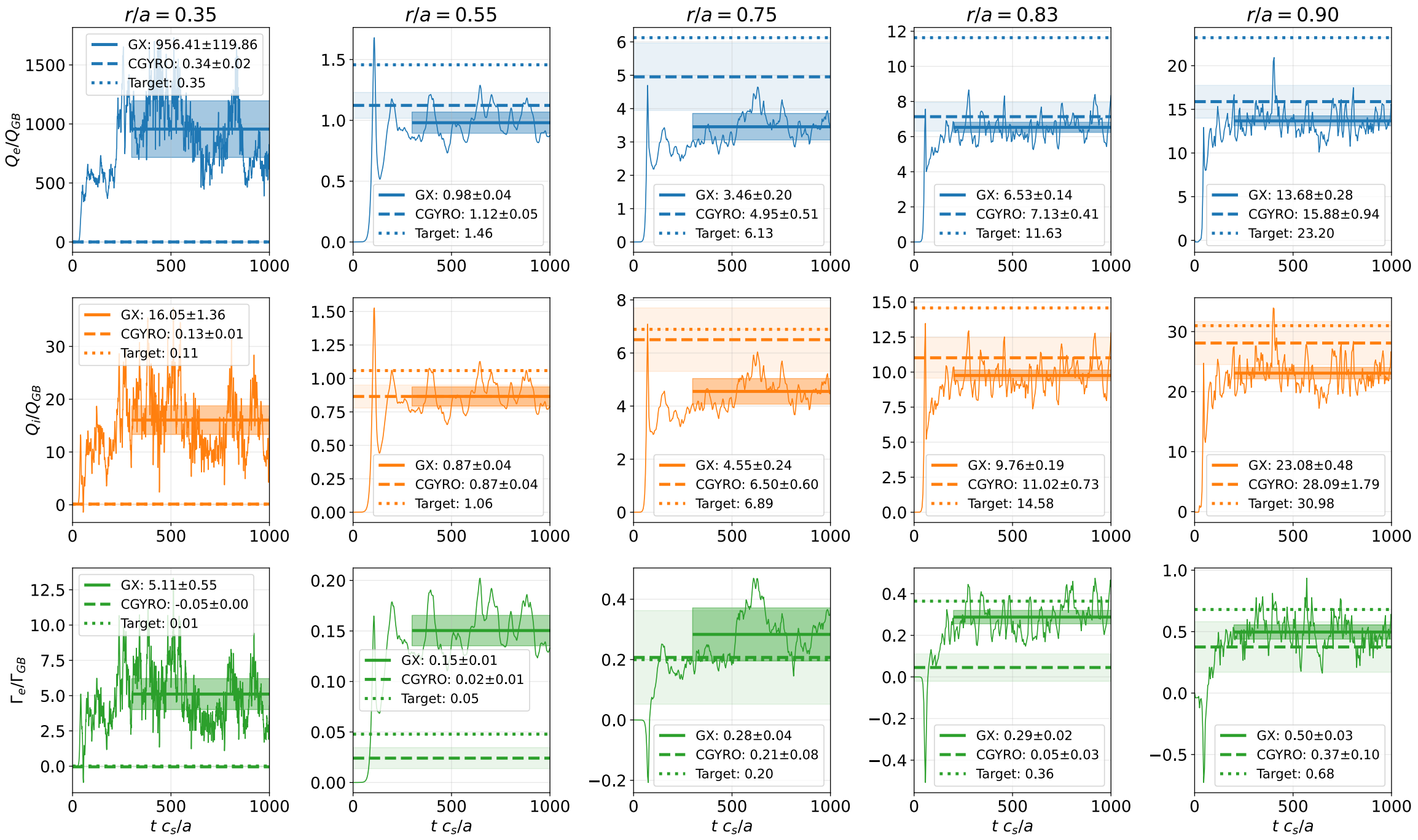}
\caption{Time traces of the electron heat flux $Q_e$ (top row), ion heat flux $Q_i$ (middle row), and electron particle flux $\Gamma_e$ (bottom row) normalized to the gyro-Bohm heat flux $Q_{GB}$ and particle  flux $\Gamma_{GB}$, as a function of normalized time $t c_s/a$ where $c_s$ is the sound speed and $a$ is the minor radius. From left to right, the fluxes at $r/a = $ [0.35, 0.55, 0.75, 0.83, 0.90] are presented. On each plot, the solid line represents the mean of the time trace at steady state calculated by GX, with $2\sigma$ uncertainty highlighted. The dashed line marks the flux computed by CGYRO with it's associated $2\sigma$ uncertainty, and the dot-dash line is the target flux computed from TRANSP power balance.}
\label{fig:nonlinear_heatflux_timeseries_combined}
\end{figure}

The time traces of the nonlinear fluxes are shown in figure \ref{fig:nonlinear_heatflux_timeseries_combined}. We note that for CGYRO, while the profiles were considered flux-matched, certain locations and channels have target fluxes outside of the $2\sigma$ uncertainty range of the transport fluxes. These simulations were considered converged since further iterations result in vanishingly small changes to the input gradients, as noted in the original paper \cite{bielajew2025gyrokinetic}. On the other hand, the transport fluxes were far from flux-matched for nonlinear GX simulations given the same profiles and gradients. At $r/a=0.35$, the fluxes $Q_e$, $Q_i$, and $\Gamma_e$ were significantly overestimated by two to three orders of magnitude compared with CGYRO calculations and with target fluxes computed from TRANSP power balance. This can be largely attributed to the MHD instability-driven diverging growth rates at low $k_y$ observed in the linear spectrum of GX, which drives enormous amounts of transport, as opposed to the CGYRO result which shows a smaller maximum growth rate at $k_y \rho_s \sim 0.3$ due to TEM. This is is because the sawtooth crashes as a loss channel is missing from the framework.

For $0.55 \leq r/a \leq 0.90$, the ion and electron heat fluxes from GX matches well with CGYRO and target fluxes to within 10 to 40\%, but the particle fluxes are roughly an order of magnitude away from the reference levels. At these locations, the dominant mode is ITG, and the dominant growth rates are very well-matched in both codes. Hence, the drive and saturation of these modes appear to be reasonably captured. It is also evident from the time traces that GX consistently underestimates the electron and ion heat fluxes, albeit by a small amount. This is likely due to the over-damping of TEM seen from the linear analysis, which reduces the turbulent drive. However, as TEM is subdominant in these locations, the effect on the heat fluxes is small. Electron particle flux shows a larger discrepancy for the same reason, as it is primarily driven by TEM, which while being subdominant, plays a significant role in particle transport. It may come as a surprise that there is a good agreement even near the edge at $r/a > 0.8$ where the effect of negative triangularity is expected to be the strongest \cite{mantica2026negative} and the discrepancy between Miller geometry and the actual plasma shape is the most significant, primarily in terms of up-down asymmetry. However, due to the modest degree of negative triangularity, ELMy H-mode pedestal, and ITG-dominated transport in the studied discharge, the edge could be more positive triangularity-like and the discrepancy could be less impactful. In more strongly shaped and ELM-free NT plasmas, the same agreement at the edge may not be expected and a higher fidelity description of the magnetic geometry would be required.

\begin{figure}[htbp]
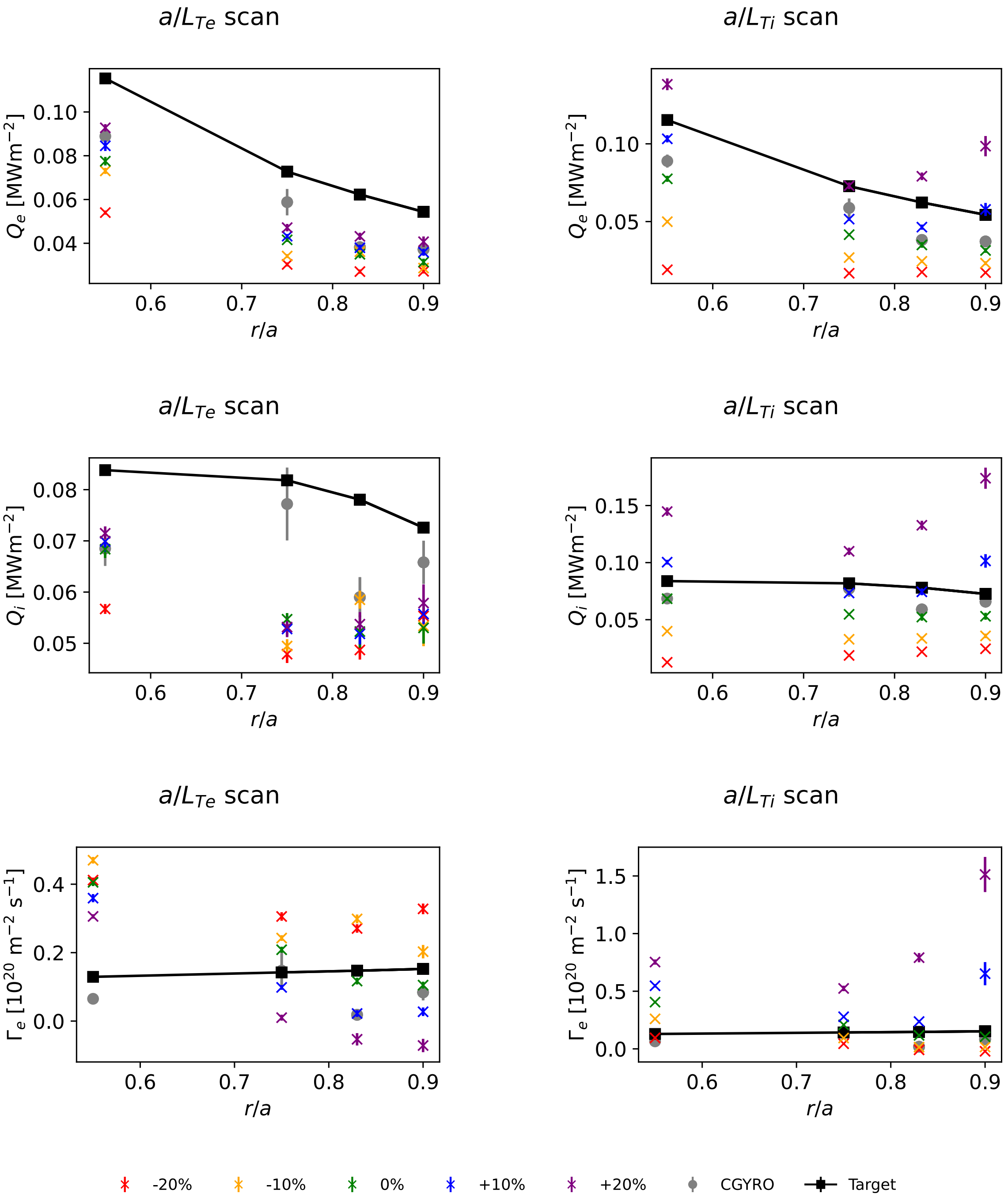

    \centering
    
    \begin{subfigure}[b]{0.45\textwidth}
        \centering
        \includesvg[width=\textwidth]{figures/etprim_scan_Qe_vs_rhoc.svg}
        \label{fig:etprim_scan_Qe_vs_rhoc}
    \end{subfigure}
    \hfill % Adds horizontal space between the two figures in the row
    \begin{subfigure}[b]{0.45\textwidth}
        \centering
        \includesvg[width=\textwidth]{figures/itprim_scan_Qe_vs_rhoc.svg}
        \label{fig:itprim_scan_Qe_vs_rhoc}
    \end{subfigure}

    % \vskip\baselineskip % Adds vertical space between the first and second row
    
    \begin{subfigure}[b]{0.45\textwidth}
        \centering
        \includesvg[width=\textwidth]{figures/etprim_scan_Qi_vs_rhoc.svg}
        \label{fig:etprim_scan_Qe_vs_rhoc}
    \end{subfigure}
    \hfill % Adds horizontal space between the two figures in the row
    \begin{subfigure}[b]{0.45\textwidth}
        \centering
        \includesvg[width=\textwidth]{figures/itprim_scan_Qi_vs_rhoc.svg}
        \label{fig:itprim_scan_Qe_vs_rhoc}
    \end{subfigure}

    % \vskip\baselineskip % Adds vertical space between the first and second row

    \begin{subfigure}[b]{0.45\textwidth}
        \centering
        \includesvg[width=\textwidth]{figures/etprim_scan_Ge_vs_rhoc.svg}
        \label{fig:etprim_scan_Qe_vs_rhoc}
    \end{subfigure}
    \hfill % Adds horizontal space between the two figures in the row
    \begin{subfigure}[b]{0.45\textwidth}
        \centering
        \includesvg[width=\textwidth]{figures/itprim_scan_Ge_vs_rhoc.svg}
        \label{fig:itprim_scan_Qe_vs_rhoc}
    \end{subfigure}

    % \vskip\baselineskip % Adds vertical space between the first and second row

    \begin{subfigure}[b]{0.80\textwidth}
        \centering
        \includesvg[width=\textwidth]{figures/gradient_scan_legend.svg}
        \label{fig:gradient_scan_legend}
    \end{subfigure}
    
    \caption{The response of electron heat flux $Q_e$ (top), ion heat flux $Q_i$ (middle), and electron particle flux $\Gamma_e$ (bottom) to the change in electron temperature gradient $a/L_{T_e}$ (left) and ion temperature gradient $a/L_{T_i}$ (right) across different radial locations $r/a$. On each plot, the black squares represent the target fluxes, gray circles represent the CGYRO converged fluxes with associated error bars, and crosses represent the GX fluxes. The colors red, orange, green, blue, and purple correspond to varying the corresponding gradient from the initial value by $-20\%$, $-10\%$, $0\%$, $+10\%$, and $+20\%$ respectively.}
    \label{fig:gradient_scan}
\end{figure}

Sensitivity scans were further performed using GX to deduce the dependence of the three flux channels on the thermodynamic gradients to provide insights to how the profiles could change in order to achieve flux-matching. In these scans, the normalized electron temperature gradient $a/L_{T_e}$ and ion temperature gradient $a/L_{T_i}$ were independently modified from their equilibrium value by $\pm10\%$ and $\pm20\%$, and the resultant change in the electron heat fluxes, ion heat fluxes, and electron particle fluxes were evaluated. Figure \ref{fig:gradient_scan} shows the result for $0.55 \leq r/a \leq 0.90$, which are ITG-dominated. As expected, the underestimated $Q_i$ can be matched to the target level by increasing $a/L_{T_i}$ and hence more strongly driven ITG transport. $Q_e$ seems to be more sensitive to $a/L_{T_i}$ than $a/L_{T_e}$. Electron heat transport is though to be primarily driven by TEM, which is sensitive to $a/L_{T_e}$ and $a/L_{n_e}$, rather than ITG, which is sensitive to $a/L_{T_i}$. However, as ITG is dominant in this plasma, ITG drive and the subsequent coupling between ion and electron transport channel via collisions seem to be dominant over direct TEM drive. Finally, $\Gamma_e$ seems to be more sensitive to $a/L_{T_e}$ than $a/L_{T_i}$. The increase in $a/L_{T_e}$ leads to a reduction of $\Gamma_e$, indicating a thermo-diffusion pinch, whereas the increase in $a/L_{T_i}$ leads to an increase of $\Gamma_e$.

\subsection{Profile prediction}
\label{sec:Profile prediction}

\begin{figure}
\centering
    \includesvg[width=0.5\textwidth]{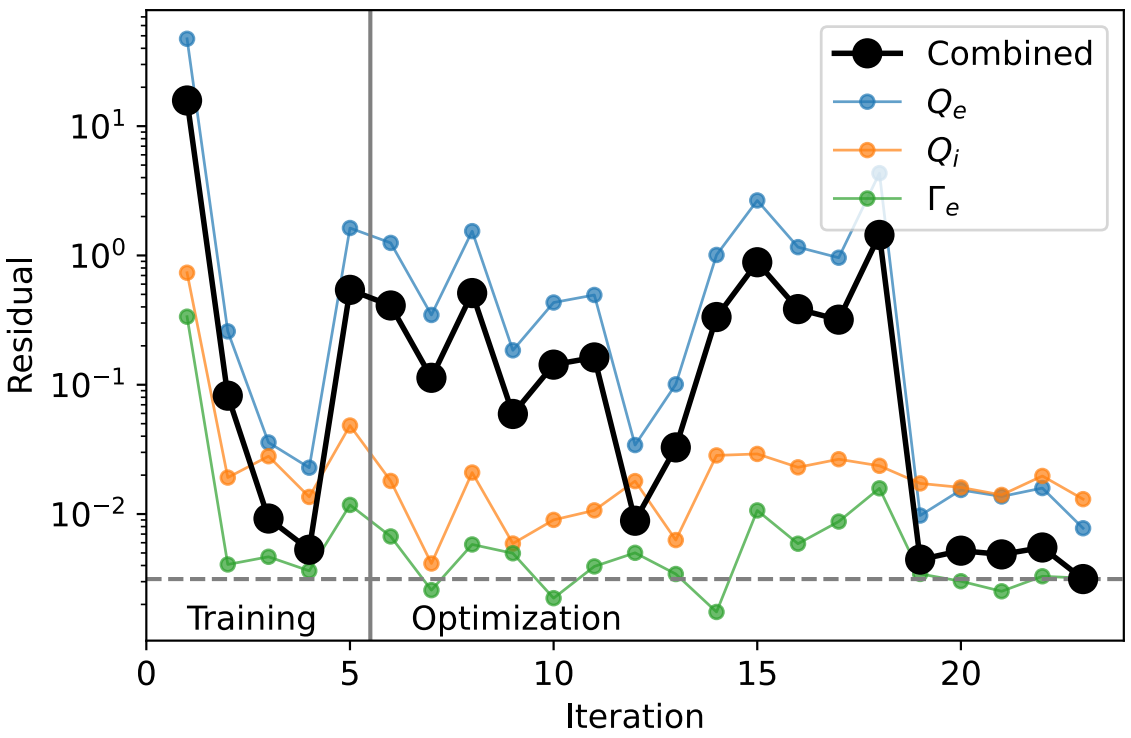}
\caption{Residual of the electron heat flux $Q_e$, ion heat flux $Q_i$, and electron particle flux $\Gamma_e$ channels in blue, orange, and green respectively, as well as the mean residual in black, plotted against iterations of PORTALS-GX evaluation. The first five iterations use the simple relaxation method to train a surrogate model, which then feeds into the Bayesian optimization algorithm to explore the parameter space and further refine the surrogate, and eventually converges to a steady level of residual. The training and optimization stages are delineated by a solid vertical line in the plot. The dotted horizontal line marks the residual of the final converged profiles.}
\label{fig:residual}
\end{figure}

Using the flux-matched PORTALS-CGYRO profile as a starting point, PORTALS-GX profile prediction was performed until convergence, as determined by tracking the residual --- the difference between the volume-integrated transport flux calculated by the turbulence code and the target flux required for steady state power balance at each iteration (see \cite{rodriguez2024enhancing} for formulation). Figure \ref{fig:residual} plots the residual in each flux channel, as well as the combined mean residual, across multiple iterations of the PORTALS-GX profile prediction for the AUG NT plasma. The convergence criterion used in this study requires the combined residual to be less than $10^{-2}$. Several more iterations were performed after this criterion is met to ensure that residual does not change significantly thereafter. In this study, a total of 23 iterations were performed. For each iteration, the time taken for surrogate training and NEO evaluation is negligible, while the GX simulation time dominates. The GX simulations were performed on the NVIDIA V100S graphics card with 4 GPUs per node. Five simulations were performed across the radial points for each iteration, and each simulation was performed within an average of around 20 GPU node-hours per radius, with simulations at $r/a=0.35$ typically taking 5 to 10 times longer than at $r/a=0.90$ due to smaller time steps. In total, this profile prediction exercise was completed within 23 iterations $\times$ 5 radial locations $\times$ 20 GPU node-hours $=$ 2300 GPU node-hours. In comparison, the PORTALS-CGYRO profile prediction performed in \cite{bielajew2025gyrokinetic} was completed in approximately 10,000 GPU node-hours. The $\sim 4 \times$ speed-up can largely be attributed to the simplified collision operator and reduced number of velocity-space moments required for convergence in GX. 

\subsubsection{Gradients}
\label{sec:Gradients}

\begin{figure}[htbp]
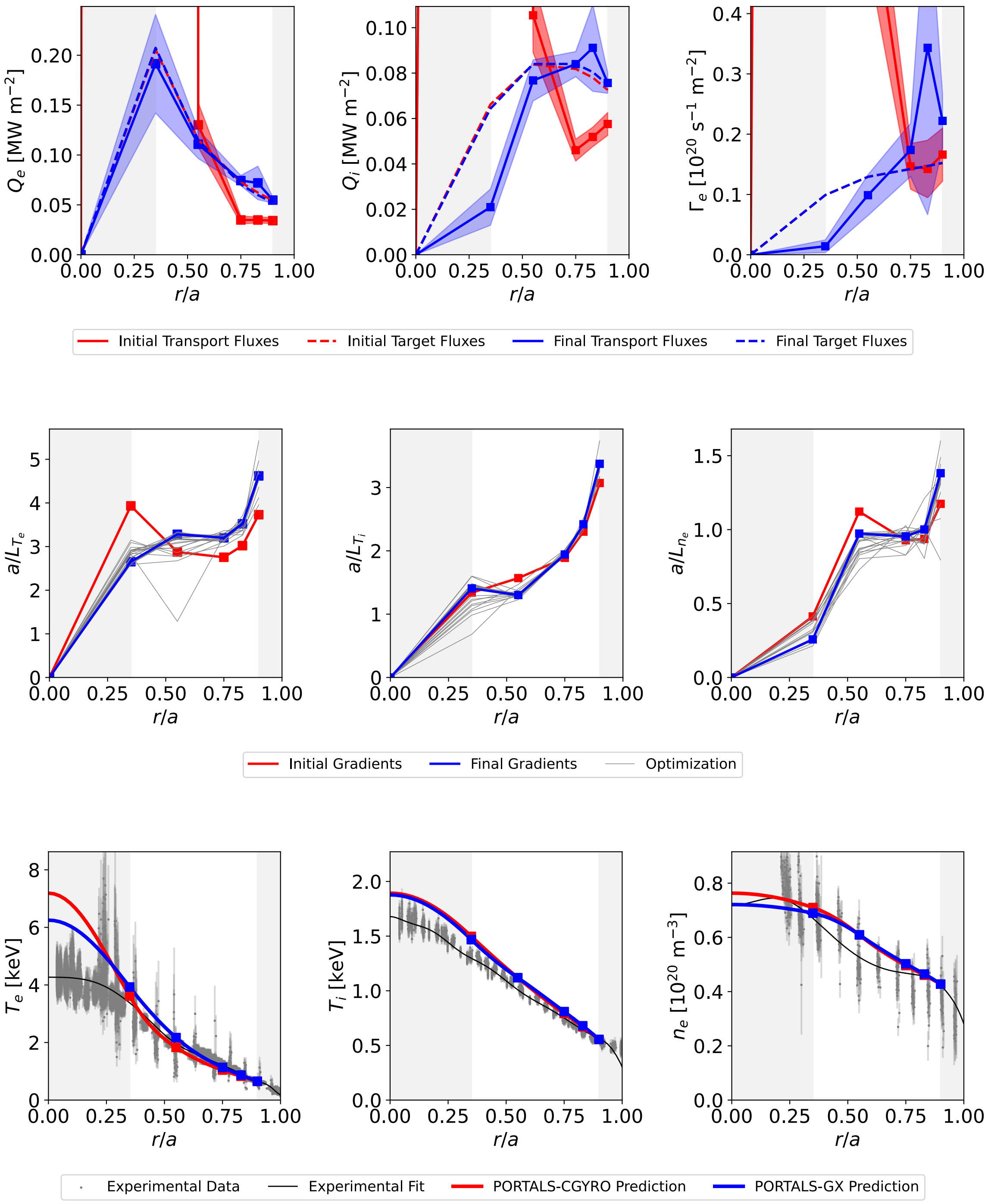

    \centering
    
    \begin{subfigure}[b]{1.00\textwidth}
        \centering
        \includesvg[width=\textwidth]{figures/converged_fluxes.svg}
        \label{fig:converged_fluxes.svg}
    \end{subfigure}

    \vskip\baselineskip % Adds vertical space between the first and second row

    \begin{subfigure}[b]{1.00\textwidth}
        \centering
        \includesvg[width=\textwidth]{figures/converged_gradients.svg}
        \label{fig:converged_gradients.svg}
    \end{subfigure}

    \vskip\baselineskip % Adds vertical space between the first and second row

    \begin{subfigure}[b]{1.00\textwidth}
        \centering
        \includesvg[width=\textwidth]{figures/converged_profiles.svg}
        \label{fig:converged_profiles.svg}
    \end{subfigure}

    \caption{Top row: the fluxes $Q_e$, $Q_i$, and $\Gamma_e$ calculated by GX with the initial profiles in red, and the final converged profiles in blue. Highlighted regions represent two standard deviations of the time-averaged fluxes. The dotted lines are the target fluxes for the initial and final profiles, which should coincide with the solid lines if flux-matching is achieved. Middle row: the normalized gradients $a/L_{T_e}$, $a/L_{T_i}$, and $a/L_{n_e}$ that produced the resulting turbulent fluxes above. The red points are the gradients evaluated in the first iteration, the blue points are the final gradients of the converged run, and the gray lines are the gradients evaluated during the intermediate iterations. Bottom row: The profiles of $T_e$, $T_i$, and $n_e$ derived by integrating the gradients, with red lines giving the PORTALS-CGYRO predicted profiles and blue lines giving the PORTALS-GX predicted profiles. The experimental measurements from Thomson scattering, ECE, and CXRS are over-plotted in gray with their associated error bars and fitting curves. The light gray shaded regions on all subplots mark locations outside of the simulation domain.}
    \label{fig:converged_profiles}
\end{figure}

The main results of the PORTALS-GX profile prediction are presented in figure \ref{fig:converged_profiles}. The gradients of the profiles predicted by PORTALS-CGYRO were used as the initial input at each radius, which are not flux-matched when evaluated with PORTALS-GX. In trying to achieve flux-matching across all three channels, $a/L_{T_e}$ at $r/a=0.35$ was significantly reduced, while the gradient at outer locations were raised. This aligns with expectations from the stand-alone gyrokinetic simulations, where in order in order to reduce the turbulent fluxes by one to two orders of magnitude to achieve flux-matching, the internal kink-ballooning mode at $r/a=0.35$ need to be stabilized by lowering the temperature gradient and hence pressure gradient drive. Conversely, the over-damped TEM contribution at greater radii need to be more strongly driven by increasing the gradients and reaching the correct levels of transport. On the other hand, the changes in $a/L_{T_i}$ between the initial and final iterations are subtle. This is also expected because ITG dynamics between GX and CGYRO are consistent, and since ITG is primarily driven by $a/L_{T_i}$, the initial gradients from PORTALS-CGYRO are already close to the flux-matched conditions for PORTALS-GX. The change to $a/L_{n_e}$ is very similar to that of $a/L_{T_e}$ as both are key drivers of TEM, and would evolve similarly when adjusting the fluxes.

\subsubsection{Fluxes}
\label{sec:Fluxes}

Examination of the flux profiles reveals that that the iterative evaluations result in the turbulent fluxes matching the target heat and particle fluxes at all but one location to within two standard deviations. It seems that at $0.55 \leq r/a \leq 0.90$, flux-matching was successful since the ITG-dominated transport was correctly modeled. However, at $r/a = 0.35$, even after stabilizing the MHD mode via reduced pressure gradient, the TEM that emerged was inaccurately calculated with the wrong dominant growth rate. This makes it challenging to arrive at a set of gradients that produces the correct fluxes across all three channels simultaneously. 

\begin{figure}[htbp]
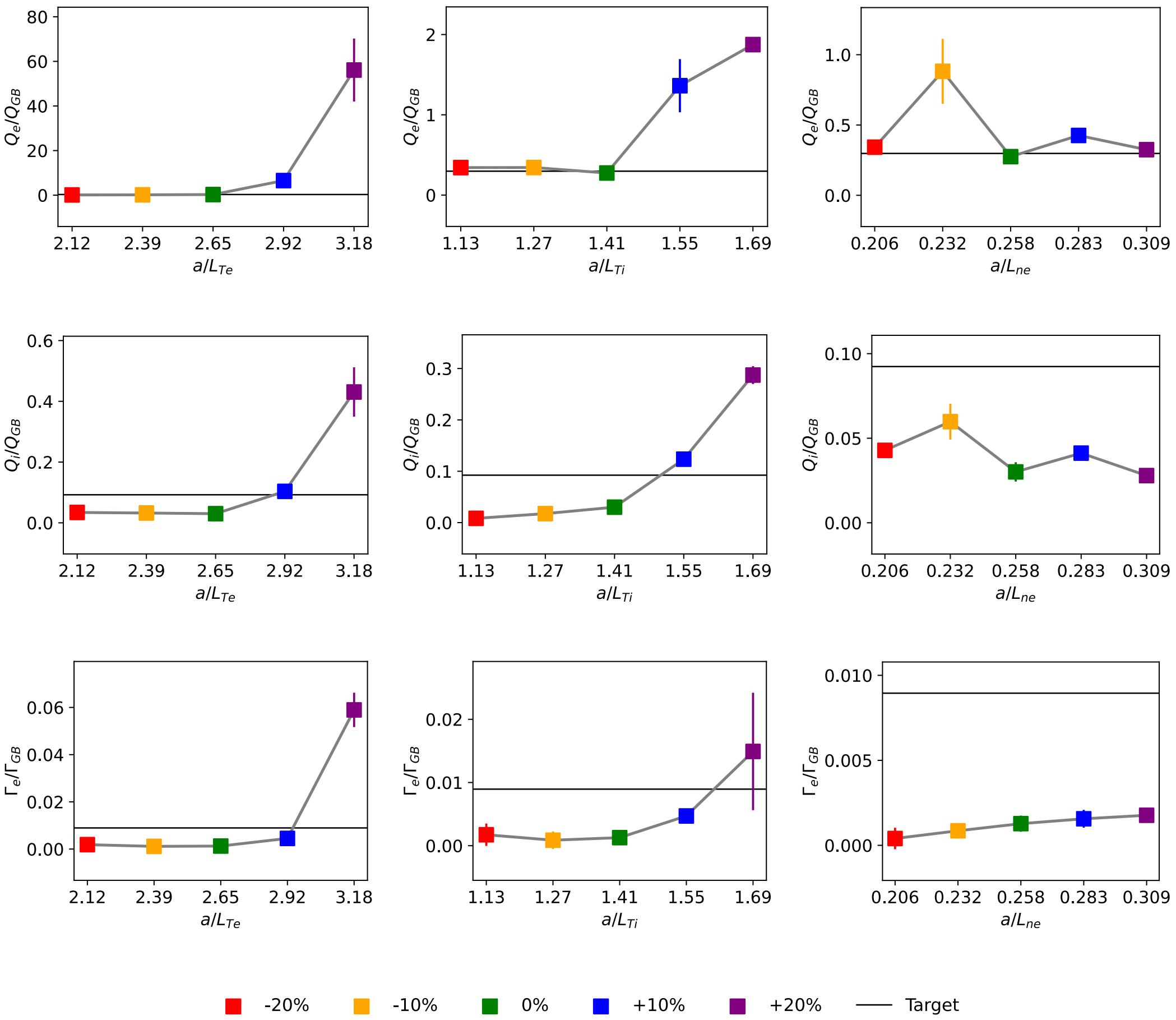

    \centering
    
    \begin{subfigure}[b]{0.30\textwidth}
        \centering
        \includesvg[width=\textwidth]{figures/Qe_vs_etprim.svg}
        \label{fig:Qe_vs_etprim}
    \end{subfigure}
    % \hfill % Adds horizontal space between the two figures in the row
    \begin{subfigure}[b]{0.30\textwidth}
        \centering
        \includesvg[width=\textwidth]{figures/Qe_vs_itprim.svg}
        \label{fig:Qe_vs_itprim}
    \end{subfigure}
    % \hfill % Adds horizontal space between the two figures in the row
    \begin{subfigure}[b]{0.30\textwidth}
        \centering
        \includesvg[width=\textwidth]{figures/Qe_vs_efprim.svg}
        \label{fig:Qe_vs_efprim}
    \end{subfigure}

    % \vskip\baselineskip % Adds vertical space between the first and second row
    
    \begin{subfigure}[b]{0.30\textwidth}
        \centering
        \includesvg[width=\textwidth]{figures/Qi_vs_etprim.svg}
        \label{fig:Qi_vs_etprim}
    \end{subfigure}
    % \hfill % Adds horizontal space between the two figures in the row
    \begin{subfigure}[b]{0.30\textwidth}
        \centering
        \includesvg[width=\textwidth]{figures/Qi_vs_itprim.svg}
        \label{fig:Qi_vs_itprim}
    \end{subfigure}
    % \hfill % Adds horizontal space between the two figures in the row
    \begin{subfigure}[b]{0.30\textwidth}
        \centering
        \includesvg[width=\textwidth]{figures/Qi_vs_efprim.svg}
        \label{fig:Qi_vs_efprim}
    \end{subfigure}

    % \vskip\baselineskip % Adds vertical space between the first and second row

    \begin{subfigure}[b]{0.30\textwidth}
        \centering
        \includesvg[width=\textwidth]{figures/Ge_vs_etprim.svg}
        \label{fig:Ge_vs_etprim}
    \end{subfigure}
    % \hfill % Adds horizontal space between the two figures in the row
    \begin{subfigure}[b]{0.30\textwidth}
        \centering
        \includesvg[width=\textwidth]{figures/Ge_vs_itprim.svg}
        \label{fig:Ge_vs_itprim}
    \end{subfigure}
    % \hfill % Adds horizontal space between the two figures in the row
    \begin{subfigure}[b]{0.30\textwidth}
        \centering
        \includesvg[width=\textwidth]{figures/Ge_vs_efprim.svg}
        \label{fig:Ge_vs_efprim}
    \end{subfigure}

    % \vskip\baselineskip % Adds vertical space between the first and second row

    \begin{subfigure}[b]{0.60\textwidth}
        \centering
        \includesvg[width=\textwidth]{figures/Q_vs_prim_scan_legend.svg}
        \label{fig:Q_vs_prim_scan_legend}
    \end{subfigure}
    
    \caption{Response of electron heat flux $Q_e$ (top row), ion heat flux $Q_i$ (middle row), and electron particle flux $\Gamma_e$ (bottom row) due to a change in normalized electron temperature gradient $a/L_{T_e}$ (left column), ion temperature gradient $a/L_{T_i}$ (middle column), and electron density gradient $a/L_{n_e}$ (right column) at $r/a=0.35$. For each plot, the respective gradient is changed from the flux-matched value by $\pm 10 \%$ and $\pm 20 \%$ while keeping other gradients fixed, and the resulting fluxes are marked by crosses with their associated error bars. The target fluxes are indicated by black horizontal lines.}
    \label{fig:gradient_scan_rhoc0.35_iter22}
\end{figure}

More specifically, at the final iteration, $Q_e$ could be matched, but $Q_i$ and $\Gamma_e$ were too low, and there was no way to change the driving gradients in a way to keep $Q_e$ the same but increase $Q_i$ and $\Gamma_e$ by the right amount. However, while the fluxes are not perfectly matched at this location, the gradients have approximately converged as slight changes in the gradients result in significant changes in the fluxes away from the flux-matched condition due to profile stiffness. To illustrate this, sensitivity scans were performed for this radial location, where the gradients were independently changed by $\pm 10 \%$ and $\pm 20 \%$ relative to the converged profiles, shown in figure \ref{fig:gradient_scan_rhoc0.35_iter22}. The sharp increase in $Q_e$ and $Q_i$ by orders of magnitude due to a small change in $a/L_{T_e}$ or $a/L_{T_i}$ highlight the marginally unstable state and stiffness of the electron and ion temperature profiles. In order to raise $Q_i$ and $\Gamma_e$ to match the target values, $a/L_{T_e}$ can be increased by about $10 \%$, However, this change would also increase $Q_e$ by an order of magnitude above the target flux. There is also no possibility of changing $a/L_{T_i}$ while consistently matching all three channels at the same time. The fluxes are not very sensitive to $a/L_{n_e}$, so changing it would not improve flux-matching. This also suggests that the TEM in this NT H-mode plasma is temperature gradient-driven rather than density gradient-driven.

\subsubsection{Profiles}
\label{sec:Profiles}

\begin{figure}[htbp]
    \centering

    \begin{subfigure}[b]{1.00\textwidth}
        \centering
        \includegraphics[width=\textwidth]{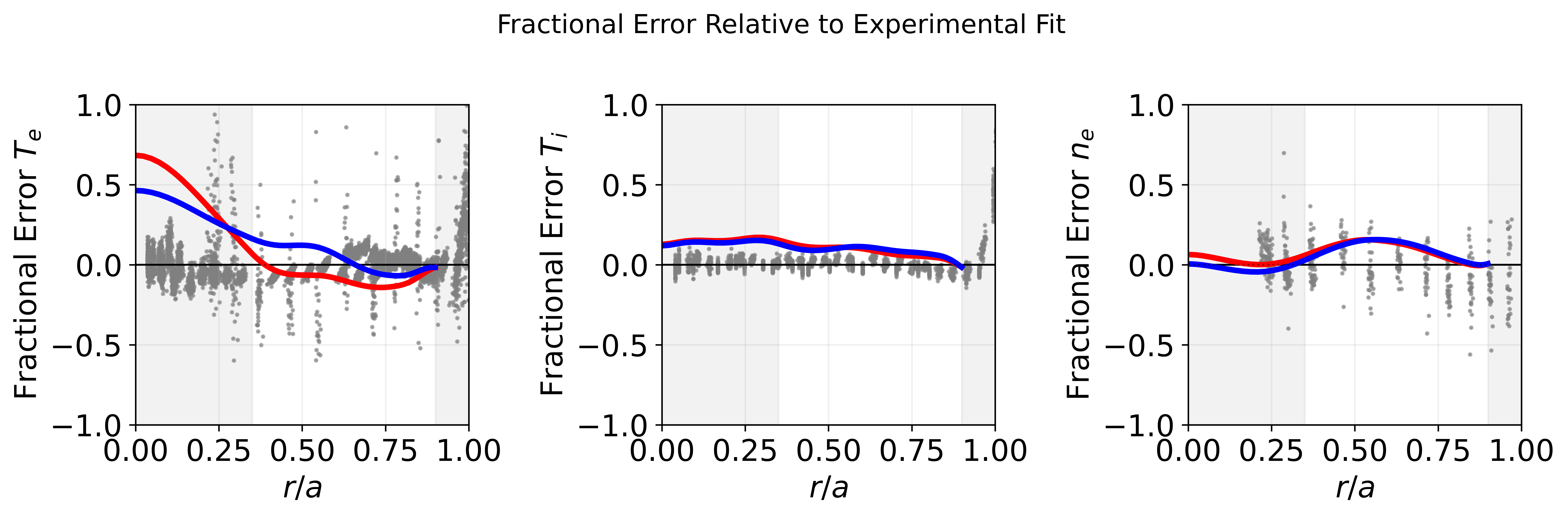}
        \label{fig:converged_profiles_error_fit.png}
    \end{subfigure}

    \begin{subfigure}[b]{1.00\textwidth}
        \centering
        \includegraphics[width=\textwidth]{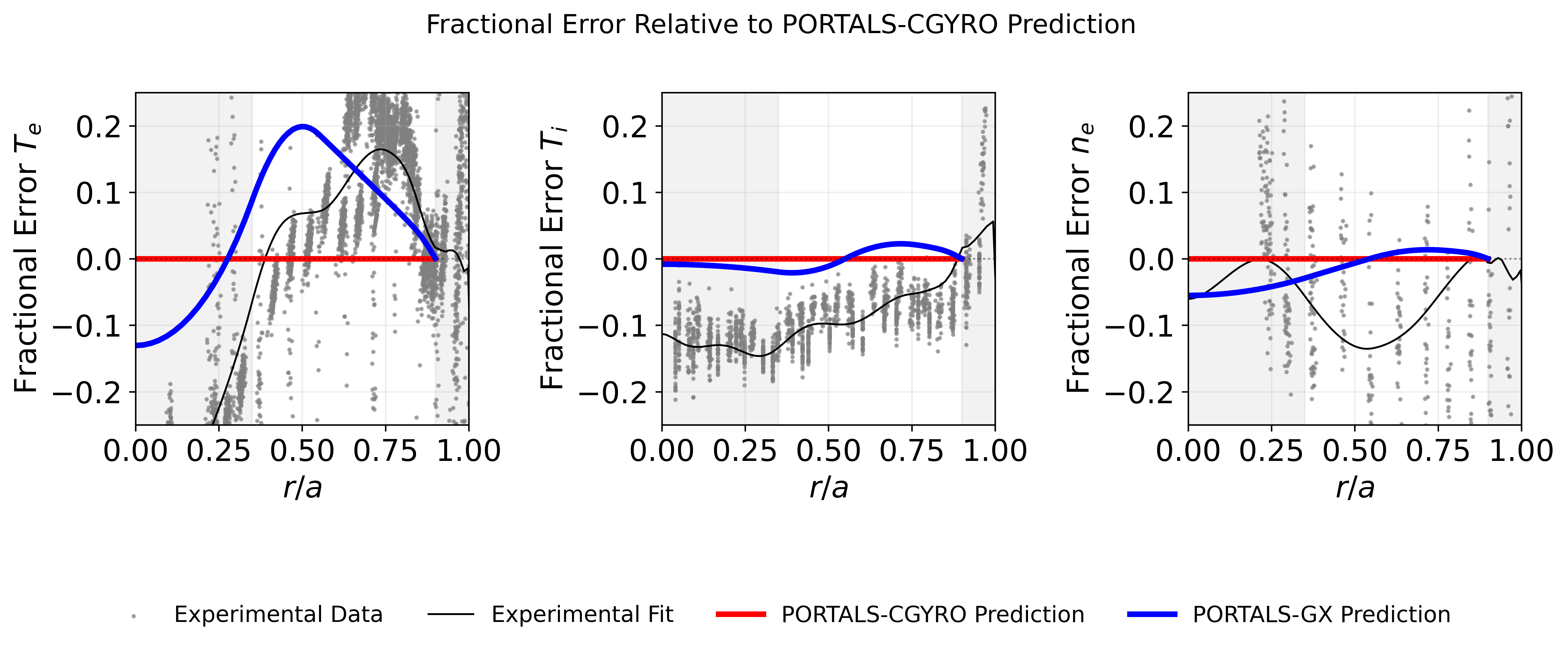}
        \label{fig:converged_profiles_error_cgyro.png}
    \end{subfigure}

    \caption{The fractional errors, defined as (quantity $-$ reference quantity)/reference quantity, of the predicted profiles and experimental data points for $T_e$ (left), $T_i$ (middle), and $n_e$ (right) channels. The experimental fits are used as the reference quantities in the top row, while PORTALS-CGYRO predicted profiles are used as the reference quantities in the bottom row. The light gray shaded regions mark locations outside of the simulation domain.}
    \label{fig:converged_profiles_error}
\end{figure}

Finally, we compare the temperature and density profiles --- the main output of the PORTALS-GX framework --- against PORTALS-CGYRO predictions and experimental measurements. As a reminder, the boundary values of temperature and density at $r/a>0.90$ are directly extracted from measurements, and the profiles within $r/a<0.35$ are extrapolated. Hence, comparisons of the predicted profiles to experimental profiles within $0.35<r/a<0.90$ are of the most interest. The fractional errors of the predicted profiles are summarized in figure \ref{fig:converged_profiles_error}.

The electron temperature profile from PORTALS-GX follows within 23\% of PORTALS-CGYRO at the outer-core, where ITG is dominant, and is within the spread of experimental measurements. Both predicted profiles deviate more from experiment at the inner-core near $r/a=0.35$ where TEM is dominant, but are still within experimental uncertainty. They diverge from experimental uncertainty range towards $r/a=0$, wherein the flattening of the measured temperature profile could be attributed to sawtooth crashes which are not included in the models. We find GX gives a closer extrapolated core electron temperature compared to CGYRO --- $T_e$ at $r/a=0$ is 4.27 keV from experimental fit, and PORTALS-GX over-predicts by 46\% at 6.25 keV while PORTALS-CGYRO over-predicts by 68\% at 7.19 keV. We interpret this as being due to GX evolving the full electromagnetic fluctuation components while CGYRO neglected $B_\parallel$. For this reason, GX qualitatively captured the effect of the sawtooth crash in the form of diverging growth rates at low $k_y$ seen in the linear simulations that drive larger heat fluxes as observed in the nonlinear simulations. In the profile prediction framework, this is suppressed by reducing the electron temperature gradient and hence pressure gradient drive self-consistently, eventually converging into an MHD-stable equilibrium with flattened electron temperature profile. However, gyrokinetic simulations are unsuitable for MHD physics, so the resulting profile is closer, but not exactly correct. 

The ion temperature profile from PORTALS-GX matches extremely well with PORTALS-CGYRO to within 2\%, and are both slightly higher than the measured ion temperature by up to 15\% for PORTALS-GX and 17\% for PORTALS-CGYRO. This reflects the accurate treatment of ITG in GX. 

Lastly, the electron density profile is also very well-matched between PORTALS-GX and PORTALS-CGYRO within the simulation domain with deviations no larger than 6\%, and they both agree with experimental fit to within 16\%. This was not expected due to the poor treatment of TEM, which was expected to be the primary driver for electron particle flux. However, since the particle flux is the 0th-order moment of the distribution function while heat flux is 2nd order, it is possible that the particle flux is less sensitive to high energy tail of the distribution function which is simplified with the lack of $\nu \propto 1/v^3$ dependence. 

Generally, all profiles predicted by PORTALS-GX agree well with PORTALS-CGYRO profiles and experimentally measured profiles to about 20\% or less, except for the larger deviation from experimental measurement for core electron temperature that PORTALS-CGYRO also observed. PORTALS-GX can be expected to reliably reproduce temperature and density profiles for core plasmas in ITG dominated regimes. However, more caution is required when assessing the profiles in TEM or MTM dominated regimes, and in the presence of MHD instabilities

\section{Conclusion}
\label{sec:Conclusion}

In this work, we have introduced PORTALS-GX, a novel profile prediction framework that couples the Bayesian optimization-based transport solver PORTALS with the GPU-native, pseudo-spectral, nonlinear gyrokinetic code GX. The framework is designed to simultaneously deliver high physics fidelity, computational speed, and geometric flexibility, with the goal of enabling profile prediction in shaped tokamaks and non-axisymmetric plasmas within a single tool. Here, its capabilities are assessed in a realistically shaped tokamak discharge. Two separate workflows, stand-alone GX simulations and PORTALS-GX profile predictions, were applied to a negative-triangularity H-mode discharge \#40869 in ASDEX Upgrade \cite{vanovac2024pedestal}, and the results were compared to CGYRO simulations and PORTALS-CGYRO predictions \cite{bielajew2025gyrokinetic} of the same discharge. This provides the first detailed benchmark of GX against CGYRO in a multi-species, finite-beta, finite-collisionality, realistically shaped tokamak scenario, as well as the first experimental validation of GX-predicted profiles in a tokamak.

Across the outer-core region at $0.55 \leq r/a \leq 0.90$, the linear growth rates and real frequencies for the dominant ITG modes computed by GX agree with CGYRO to within a few percent, and the saturated nonlinear ion and electron heat fluxes agree to within $10-40\%$. This agreement supports the combined use of Miller geometry and the Dougherty collision operator for modeling ITG-dominated heat transport under the conditions examined here. However, GX underpredicts TEM growth rates and electron particle and heat fluxes where TEM contributions coexist with dominant ITG turbulence. Thus, ITG dominance alone does not establish the accuracy of all transport channels, particularly when kinetic-electron effects contribute appreciably to electron heat and particle transport. We attribute these discrepancies primarily to the simplified collision treatment, particularly excessive collisional damping of high-energy trapped electrons associated with the velocity-independent collision frequency. The discrepancies increase with collisionality and are most pronounced toward the edge. Furthermore, MTMs identified by CGYRO at low $k_y$ are absent in GX, consistent with the absence of parallel resistivity through electron-ion friction in the Dougherty operator. While this is of limited consequence for the present low-beta AUG plasma, it represents a potential limitation for applications in which MTMs contribute appreciably to transport, including some high-$beta$ scenarios, spherical tokamaks, and pedestal modeling. GX also captures an additional low-$k_y$ electromagnetic instability at $r/a = 0.35$ that is absent in the CGYRO simulations. This difference may arise from the treatment of the parallel magnetic perturbation $\delta B_\parallel$. We tentatively identify the mode as a coupled internal kink-ballooning instability, consistent with the growth rate spectrum, ballooning structure, observed sawtooth activity, and the proximity to the $q=1$ rational flux surface. A more definitive identification will require dedicated comparative studies with $\delta B_\parallel$ enabled in CGYRO. 

PORTALS-GX provides reliable profile predictions in ITG-dominated regimes in tokamaks. The framework converges on flux-matched $T_e$, $T_i$, and $n_e$ profiles across most of the radial domain in 23 iterations ($\sim 2300$ GPU node-hours), with predicted profiles agreeing with both PORTALS-CGYRO predictions and experimental measurements to within 20\%. In the deep core at $r/a = 0.35$ where TEM dominates, simultaneous flux matching across all three channels is not achievable, and the predicted profiles deviate more significantly from CGYRO predictions and experiment.

These findings also have broader implications for the use of GX in stellarator transport modeling and optimization. Previous applications include the development of turbulence proxies \cite{landreman2025does}, turbulence optimization \cite{kim2024optimization}, and reactor profile prediction \cite{guttenfelder2025predictions}. The relevance of the collision model limitations identified here depends on the electron treatment, turbulence regime, and transport channels considered. For studies restricted to ITG turbulence with adiabatic electrons, the kinetic electron collision effects identified in this work are absent. The findings here therefore primarily inform extensions of such studies to kinetic electrons and more general turbulence regimes. When kinetic electrons are retained, however, ITG dominance alone does not establish the accuracy of all transport channels: agreement in ion heat transport can coexist with discrepancies in electron heat and particle transport. Applications extending to regimes with contributions from TEM or MTM consequently require particular scrutiny of the collision treatment, especially where electron dynamics determine transport levels or optimization outcomes. For multichannel profile prediction, this assessment must encompass all evolved channels, since errors in individual fluxes can affect the self-consistent profiles. A collision-model sensitivity studies and targeted benchmarks under the geometry and plasma conditions relevant to each application is therefore recommended.

This work motivates the implementation of improved collision operators in GX, such as the multi-species extension of the Dougherty operator \cite{francisquez2022improved} or the Sugama operator \cite{sugama2009linearized}, in order to better model TEM and MTM dominated plasmas. It is important to note, however, that one of the primary advantages of GX is its speed due to efficient velocity-space discretizations in Laguerre-Hermite moment basis and cheap collision model that is sparse in this moment space. A more expensive collision model could reduce this advantage, but the velocity-space representation provides a separate opportunity to obtain converged nonlinear fluxes at modest resolution and remains available with more complete collision operators. Any remaining speed advantage should then be re-established through matched accuracy and performance benchmarks against e.g. CGYRO. The present results therefore motivate retaining a choice of collision models: the simplified operator offers an efficient option where its transport predictions have been validated, while more advanced operators could extend the range of regimes that GX can model reliably. Extending the geometry parametrization in GX to MXH \cite{arbon2021rapidly} will also be crucial for modeling advanced tokamak shaping scenarios that includes squareness and up-down asymmetry. As geometrical flexibility is a primary goal for the PORTALS-GX framework, application of the profile prediction workflow to a stellarator equilibrium like W7-X for further experimental validation will be an important next step.

\section*{Acknowledgment}
\label{sec:Acknowledgment}

This work is supported by the Agency for Science, Technology and Research (A*STAR), Singapore, under the National Science Scholarship (BS-PhD), and by the United States Department of Energy under Award DE-SC0014264. This work has been carried out within the framework of the EUROfusion Consortium, funded by the European Union via the Euratom Research and Training Programme under Grant Agreement No. 101052200. Views and opinions expressed are, however, those of the authors only and do not necessarily reflect those of the European Union or the European Commission. Neither the European Union nor the European Commission can be held responsible for them. The authors thank Noah Mandell for developing and maintaining the GX code. The authors acknowledge the MIT Office of Research Computing and Data (ORCD), and the National Energy Research Scientific Computing Center (NERSC), a Department of Energy User Facility using NERSC award FES-ERCAP0031419, for providing high performance computing resources that have contributed to the research results reported within this paper.

\bibliographystyle{ieeetr}
\bibliography{citations}

\begin{thebibliography}{10}

\bibitem{rodriguez2024enhancing}
P.~Rodriguez-Fernandez, N.~Howard, A.~Saltzman, S.~Kantamneni, J.~Candy, C.~Holland, M.~Balandat, S.~Ament, and A.~White, ``Enhancing predictive capabilities in fusion burning plasmas through surrogate-based optimization in core transport solvers,'' {\em Nuclear Fusion}, vol.~64, no.~7, p.~076034, 2024.

\bibitem{mandell2024gx}
N.~R. Mandell, W.~Dorland, I.~Abel, R.~Gaur, P.~Kim, M.~Martin, and T.~Qian, ``Gx: a gpu-native gyrokinetic turbulence code for tokamak and stellarator design,'' {\em Journal of Plasma Physics}, vol.~90, no.~4, p.~905900402, 2024.

\bibitem{vanovac2024pedestal}
B.~Vanovac, M.~Dunne, T.~P{\"u}tterich, T.~Happel, J.~Hobirk, D.~Silvagni, M.~Faitsch, K.~Lee, G.~Conway, R.~Bielajew, {\em et~al.}, ``Pedestal properties of negative triangularity discharges in asdex upgrade,'' {\em Plasma Physics and Controlled Fusion}, vol.~66, no.~11, p.~115005, 2024.

\bibitem{iter1999chapter}
I.~P. B. E.~G. on~Confinement, Transport, C.~Modelling, and I.~P. B.~E. Database, ``Chapter 2: plasma confinement and transport,'' {\em Nucl. Fusion}, vol.~39, p.~2175, 1999.

\bibitem{yamada2005characterization}
H.~Yamada, J.~Harris, A.~Dinklage, E.~Ascasibar, F.~Sano, S.~Okamura, J.~Talmadge, U.~Stroth, A.~Kus, S.~Murakami, {\em et~al.}, ``Characterization of energy confinement in net-current free plasmas using the extended international stellarator database,'' {\em Nuclear Fusion}, vol.~45, no.~12, pp.~1684--1693, 2005.

\bibitem{rodriguez2020predictions}
P.~Rodriguez-Fernandez, N.~T. Howard, M.~Greenwald, A.~Creely, J.~W. Hughes, J.~C. Wright, C.~Holland, Y.~Lin, F.~Sciortino, S.~Team, {\em et~al.}, ``Predictions of core plasma performance for the sparc tokamak,'' {\em Journal of Plasma Physics}, vol.~86, no.~5, p.~865860503, 2020.

\bibitem{howard2021gyrokinetic}
N.~Howard, P.~Rodriguez-Fernandez, C.~Holland, J.~Rice, M.~Greenwald, J.~Candy, and F.~Sciortino, ``Gyrokinetic simulation of turbulence and transport in the sparc tokamak,'' {\em Physics of Plasmas}, vol.~28, no.~7, 2021.

\bibitem{pankin2025transp}
A.~Y. Pankin, J.~Breslau, M.~Gorelenkova, R.~Andre, B.~Grierson, J.~Sachdev, M.~Goliyad, and G.~Perumpilly, ``Transp integrated modeling code for interpretive and predictive analysis of tokamak plasmas,'' {\em Computer Physics Communications}, vol.~312, p.~109611, 2025.

\bibitem{belli2008kinetic}
E.~Belli and J.~Candy, ``Kinetic calculation of neoclassical transport including self-consistent electron and impurity dynamics,'' {\em Plasma Physics and Controlled Fusion}, vol.~50, no.~9, p.~095010, 2008.

\bibitem{staebler2007theory}
G.~Staebler, J.~Kinsey, and R.~Waltz, ``A theory-based transport model with comprehensive physics,'' {\em Physics of Plasmas}, vol.~14, no.~5, 2007.

\bibitem{candy2016high}
J.~Candy, E.~A. Belli, and R.~Bravenec, ``A high-accuracy eulerian gyrokinetic solver for collisional plasmas,'' {\em Journal of Computational Physics}, vol.~324, pp.~73--93, 2016.

\bibitem{guttenfelder2025predictions}
W.~Guttenfelder, N.~Mandell, G.~Le~Bars, L.~Singh, A.~Bader, K.~C. Mata, J.~Canik, L.~Carbajal, A.~Cerfon, N.~Davila, {\em et~al.}, ``Predictions of core plasma performance for the infinity two fusion pilot plant,'' {\em Journal of Plasma Physics}, vol.~91, no.~3, p.~E83, 2025.

\bibitem{qian2022stellarator}
T.~Qian, B.~Buck, R.~Gaur, N.~Mandell, P.~Kim, and W.~Dorland, ``Stellarator profile predictions using trinity3d and gx,'' in {\em APS Division of Plasma Physics Meeting Abstracts}, vol.~2022, pp.~BO03--006, 2022.

\bibitem{landreman2013comparison}
M.~Landreman, H.~M. Smith, A.~Moll{\'e}n, and P.~Helander, ``Comparison of particle trajectories and collision operators for collisional transport in nonaxisymmetric plasmas,'' {\em arXiv preprint arXiv:1312.6058}, 2013.

\bibitem{jenko2000electron}
F.~Jenko, W.~Dorland, M.~Kotschenreuther, and B.~Rogers, ``Electron temperature gradient driven turbulence,'' {\em Physics of plasmas}, vol.~7, no.~5, pp.~1904--1910, 2000.

\bibitem{merlo2016linear}
G.~Merlo, O.~Sauter, S.~Brunner, A.~Burckel, Y.~Camenen, F.~Casson, W.~Dorland, E.~Fable, T.~G{\"o}rler, F.~Jenko, {\em et~al.}, ``Linear multispecies gyrokinetic flux tube benchmarks in shaped tokamak plasmas,'' {\em Physics of plasmas}, vol.~23, no.~3, 2016.

\bibitem{howard2024simultaneous}
N.~Howard, P.~Rodriguez-Fernandez, C.~Holland, T.~Odstrcil, B.~Grierson, F.~Sciortino, G.~McKee, Z.~Yan, G.~Wang, T.~Rhodes, {\em et~al.}, ``Simultaneous reproduction of experimental profiles, fluxes, transport coefficients, and turbulence characteristics via nonlinear gyrokinetic profile predictions in a diii-d iter similar shape plasma,'' {\em Physics of Plasmas}, vol.~31, no.~3, 2024.

\bibitem{landreman2025does}
M.~Landreman, J.~Y. Choi, C.~Alves, P.~Balaprakash, R.~M. Churchill, R.~Conlin, and G.~Roberg-Clark, ``How does ion temperature gradient turbulence depend on magnetic geometry? insights from data and machine learning,'' {\em arXiv preprint arXiv:2502.11657}, 2025.

\bibitem{dougherty1964model}
J.~Dougherty, ``Model fokker-planck equation for a plasma and its solution,'' {\em The Physics of Fluids}, vol.~7, no.~11, pp.~1788--1799, 1964.

\bibitem{bielajew2025gyrokinetic}
R.~Bielajew, B.~Vanovac, N.~Howard, P.~Rodriguez-Fernandez, L.~Aucone, G.~Conway, T.~Happel, C.~Holland, P.~Mantica, J.~Schellpfeffer, {\em et~al.}, ``Gyrokinetic profile prediction and validation of a negative triangularity plasma in asdex upgrade,'' {\em Nuclear Fusion}, vol.~65, no.~8, p.~086042, 2025.

\bibitem{aucone2024experiments}
L.~Aucone, P.~Mantica, T.~Happel, J.~Hobirk, T.~P{\"u}tterich, B.~Vanovac, C.~Zimmermann, M.~Bernert, T.~Bolzonella, M.~Cavedon, {\em et~al.}, ``Experiments and modelling of negative triangularity asdex upgrade plasmas in view of dtt scenarios,'' {\em Plasma Physics and Controlled Fusion}, vol.~66, no.~7, p.~075013, 2024.

\bibitem{fischer2016coupling}
R.~Fischer, A.~Bock, M.~Dunne, J.~Fuchs, L.~Giannone, K.~Lackner, P.~McCarthy, E.~Poli, R.~Preuss, M.~Rampp, {\em et~al.}, ``Coupling of the flux diffusion equation with the equilibrium reconstruction at asdex upgrade,'' {\em Fusion Science and Technology}, vol.~69, no.~2, pp.~526--536, 2016.

\bibitem{kurzan2011edge}
B.~Kurzan and H.~Murmann, ``Edge and core thomson scattering systems and their calibration on the asdex upgrade tokamak,'' {\em Review of scientific instruments}, vol.~82, no.~10, 2011.

\bibitem{rathgeber2013estimation}
S.~Rathgeber, L.~Barrera, T.~Eich, R.~Fischer, B.~Nold, W.~Suttrop, M.~Willensdorfer, E.~Wolfrum, and A.~U. Team, ``Estimation of edge electron temperature profiles via forward modelling of the electron cyclotron radiation transport at asdex upgrade,'' {\em Plasma Physics and Controlled Fusion}, vol.~55, no.~2, p.~025004, 2013.

\bibitem{viezzer2012high}
E.~Viezzer, T.~P{\"u}tterich, R.~Dux, R.~McDermott, A.~U. Team, {\em et~al.}, ``High-resolution charge exchange measurements at asdex upgrade,'' {\em Review of scientific Instruments}, vol.~83, no.~10, 2012.

\bibitem{mcdermott2017extensions}
R.~McDermott, A.~Lebschy, B.~Geiger, C.~Bruhn, M.~Cavedon, M.~Dunne, R.~Dux, R.~Fischer, A.~Kappatou, T.~P{\"u}tterich, {\em et~al.}, ``Extensions to the charge exchange recombination spectroscopy diagnostic suite at asdex upgrade,'' {\em Review of Scientific Instruments}, vol.~88, no.~7, 2017.

\bibitem{fischer2010integrated}
R.~Fischer, C.~Fuchs, B.~Kurzan, W.~Suttrop, E.~Wolfrum, and A.~U. Team, ``Integrated data analysis of profile diagnostics at asdex upgrade,'' {\em Fusion science and technology}, vol.~58, no.~2, pp.~675--684, 2010.

\bibitem{terry2008validation}
P.~Terry, M.~Greenwald, J.-N. Leboeuf, G.~McKee, D.~Mikkelsen, W.~Nevins, D.~Newman, D.~Stotler, T.~T.~F. US, {\em et~al.}, ``Validation in fusion research: Towards guidelines and best practices,'' {\em Physics of Plasmas}, vol.~15, no.~6, 2008.

\bibitem{arbon2021rapidly}
R.~Arbon, J.~Candy, and E.~A. Belli, ``Rapidly-convergent flux-surface shape parameterization,'' {\em Plasma Physics and Controlled Fusion}, vol.~63, no.~1, p.~012001, 2021.

\bibitem{miller1998noncircular}
R.~Miller, M.-S. Chu, J.~Greene, Y.~Lin-Liu, and R.~Waltz, ``Noncircular, finite aspect ratio, local equilibrium model,'' {\em Physics of Plasmas}, vol.~5, no.~4, 1998.

\bibitem{sugama2009linearized}
H.~Sugama, T.-H. Watanabe, and M.~Nunami, ``Linearized model collision operators for multiple ion species plasmas and gyrokinetic entropy balance equations,'' {\em Physics of Plasmas}, vol.~16, no.~11, 2009.

\bibitem{creely2019criteria}
A.~Creely, P.~Rodriguez-Fernandez, G.~Conway, S.~Freethy, N.~Howard, A.~White, and A.~U. Team, ``Criteria for the importance of multi-scale interactions in turbulent transport simulations,'' {\em Plasma Physics and Controlled Fusion}, vol.~61, no.~8, p.~085022, 2019.

\bibitem{dimits2000comparisons}
A.~M. Dimits, G.~Bateman, M.~Beer, B.~Cohen, W.~Dorland, G.~Hammett, C.~Kim, J.~Kinsey, M.~Kotschenreuther, A.~Kritz, {\em et~al.}, ``Comparisons and physics basis of tokamak transport models and turbulence simulations,'' {\em Physics of Plasmas}, vol.~7, no.~3, pp.~969--983, 2000.

\bibitem{horton1999drift}
W.~Horton, ``Drift waves and transport,'' {\em Reviews of Modern Physics}, vol.~71, no.~3, p.~735, 1999.

\bibitem{doyle2007chapter}
E.~Doyle, W.~Houlberg, Y.~Kamada, V.~Mukhovatov, T.~Osborne, A.~Polevoi, G.~Bateman, J.~Connor, J.~Cordey, T.~Fujita, {\em et~al.}, ``Chapter 2: Plasma confinement and transport,'' {\em Nuclear Fusion}, vol.~47, no.~6, pp.~S18--S127, 2007.

\bibitem{xanthopoulos2007gyrokinetic}
P.~Xanthopoulos and F.~Jenko, ``Gyrokinetic analysis of linear microinstabilities for the stellarator wendelstein 7-x,'' {\em Physics of plasmas}, vol.~14, no.~4, 2007.

\bibitem{ryter2003electron}
F.~Ryter, G.~Tardini, F.~De~Luca, H.-U. Fahrbach, F.~Imbeaux, A.~Jacchia, K.~Kirov, F.~Leuterer, P.~Mantica, A.~Peeters, {\em et~al.}, ``Electron heat transport in asdex upgrade: experiment and modelling,'' {\em Nuclear fusion}, vol.~43, no.~11, pp.~1396--1404, 2003.

\bibitem{ida2021characteristics}
K.~Ida, M.~Yoshinuma, K.~Tanaka, M.~Nakata, T.~Kobayashi, Y.~Fujiwara, R.~Sakamoto, G.~Motojima, S.~Masuzaki, and L.~E. Group, ``Characteristics of plasma parameters and turbulence in the isotope-mixing and the non-mixing states in hydrogen--deuterium mixture plasmas in the large helical device,'' {\em Nuclear Fusion}, vol.~61, no.~1, p.~016012, 2021.

\bibitem{guttenfelder2019initial}
W.~Guttenfelder, S.~M. Kaye, D.~Kriete, R.~E. Bell, A.~Diallo, B.~P. LeBlanc, G.~R. McKee, M.~Podesta, S.~A. Sabbagh, and D.~R. Smith, ``Initial transport and turbulence analysis and gyrokinetic simulation validation in nstx-u l-mode plasmas,'' {\em Nuclear Fusion}, vol.~59, no.~5, p.~056027, 2019.

\bibitem{mcclenaghan2023transition}
J.~McClenaghan, T.~Slendebroek, G.~M. Staebler, S.~P. Smith, O.~M. Meneghini, B.~A. Grierson, K.~E. Thome, G.~Avdeeva, L.~L. Lao, J.~Candy, {\em et~al.}, ``Transition from itg to mtm linear instabilities near pedestals of high density plasmas,'' {\em Physics of Plasmas}, vol.~30, no.~4, 2023.

\bibitem{brioschi2026impact}
D.~Brioschi, A.~Di~Siena, R.~Bilato, A.~Bottino, T.~Hayward-Schneider, A.~Mishchenko, E.~Poli, A.~Zocco, and F.~Jenko, ``Impact of fast ions and fishbones on core turbulence at rational surfaces via global gyrokinetic gene simulations,'' {\em Nuclear Fusion}, vol.~66, no.~7, p.~076004, 2026.

\bibitem{mantica2026negative}
P.~Mantica, L.~Aucone, A.~Balestri, A.~Mariani, R.~Ambrosino, J.~Ball, A.~Castaldo, S.~Coda, T.~Happel, J.~Hobirk, {\em et~al.}, ``Negative triangularity studies in view of dtt operations,'' {\em Plasma Physics and Controlled Fusion}, 2026.

\bibitem{kim2024optimization}
P.~Kim, S.~Buller, R.~Conlin, W.~Dorland, D.~W. Dudt, R.~Gaur, R.~Jorge, E.~Kolemen, M.~Landreman, N.~R. Mandell, {\em et~al.}, ``Optimization of nonlinear turbulence in stellarators,'' {\em Journal of Plasma Physics}, vol.~90, no.~2, p.~905900210, 2024.

\bibitem{francisquez2022improved}
M.~Francisquez, J.~Juno, A.~Hakim, G.~W. Hammett, and D.~R. Ernst, ``Improved multispecies dougherty collisions,'' {\em Journal of Plasma Physics}, vol.~88, no.~3, p.~905880303, 2022.

\end{thebibliography}

\end{document}